\documentclass[10pt,letterpaper]{article}
\usepackage[hmargin=1.1in,vmargin=1in]{geometry}
\usepackage[T1]{fontenc}
\usepackage{lmodern}
\usepackage{amsmath,amssymb,amsthm,booktabs}
\usepackage{enumitem}
\usepackage{tikz}
\usetikzlibrary{arrows.meta,positioning,calc,fit}
\usepackage{microtype}
\usepackage[hidelinks]{hyperref}
\usepackage[capitalize,noabbrev]{cleveref}
\setlist{itemsep=2pt,parsep=0pt,topsep=4pt}
\numberwithin{equation}{section}
\newtheorem{theorem}{Theorem}[section]
\newtheorem{lemma}[theorem]{Lemma}
\newtheorem{proposition}[theorem]{Proposition}
\newtheorem{corollary}[theorem]{Corollary}
\theoremstyle{definition}
\newtheorem{definition}[theorem]{Definition}
\newtheorem{example}[theorem]{Example}
\theoremstyle{remark}
\newtheorem{remark}[theorem]{Remark}
\crefname{example}{Example}{Examples}
\crefname{remark}{Remark}{Remarks}
\newenvironment{keywords}{\par\smallskip\noindent\small\textbf{Keywords.}\ }{\par}
\newenvironment{MSCcodes}{\par\smallskip\noindent\small\textbf{MSC 2020.}\ }{\par}
\newcommand{\K}{\mathbb F}
\newcommand{\Fq}{\mathbb F_q}
\newcommand{\Ft}{\mathbb F_2}
\newcommand{\EF}{\mathcal E_{\K}}
\newcommand{\free}[1]{\K\langle #1\rangle}
\newcommand{\ax}{\mathcal A}
\newcommand{\eval}[1]{\widehat{#1}}
\newcommand{\val}{\operatorname{Val}}
\newcommand{\depth}{\operatorname{depth}}
\newcommand{\tr}{\operatorname{tr}}
\newcommand{\bool}{\mathrm{bool}}
\newcommand{\eps}{\varepsilon}
\newcommand{\x}{\mathbf x}
\newcommand{\y}{\mathbf y}
\newcommand{\T}{\mathsf T}

\newcommand{\Eqs}{\mathcal E}
\newcommand{\Span}{\operatorname{span}}

\newcommand{\Eqv}[2]{\mathord{[\![}#1=#2\mathord{]\!]}}
\newcommand{\enc}[2]{\mathord{[\![}#1\mathord{]\!]}_{#2}}
\title{Polynomial equivalence of Frege and noncommutative formula IPS over fixed finite fields}
\author{Minhao Liu}
\makeatletter
\renewcommand{\maketitle}{%
  \begin{center}
    {\LARGE\bfseries \@title\par}
    \medskip
    {\large \@author\par}
    \smallskip
    {\small Texas Tech University, Lubbock, TX 79409, USA.\par}
  \end{center}}
\makeatother
\renewenvironment{abstract}
  {\par\medskip\begingroup\small\noindent\textbf{Abstract.}\ }
  {\par\endgroup\smallskip}
\date{}
\hypersetup{pdftitle={Polynomial Equivalence of Frege and Noncommutative Formula IPS over Fixed Finite Fields},pdfauthor={Minhao Liu},pdfsubject={Proof complexity and polynomial identities},pdfkeywords={Frege, ideal proof system, noncommutative formulas, weighted automata}}
\begin{document}
\maketitle

\begin{abstract}
Li, Tzameret, and Wang (SIAM J. Comput., 47 (2018), pp.~1424--1462)
showed that Frege
proofs can be converted with polynomial overhead into refutations in
the noncommutative formula ideal proof system (IPS), and that over
$\Ft$ the converse holds with quasipolynomial overhead. They left open
whether the converse can be made polynomial. We show that it can. Over
every fixed finite field, Frege and noncommutative formula IPS
polynomially simulate each other on unsatisfiable CNF formulas, with no
bound on the degree of the certificate. The quasipolynomial loss in
the earlier argument comes from splitting a formula into homogeneous
components. We avoid homogenization. For each variable occurrence in
a formula we consider the product that remains to be read after that
occurrence. When the formula computes zero, the reachable row space of
an automaton whose states are the occurrences consists of vanishing
linear combinations of these products, and a reduced echelon basis of
that space gives an order in which they can be proved one after
another. Over an arbitrary field this yields, for every noncommutative
formula of size $s$ and depth $d$ that computes the zero polynomial,
a proof of the identity from the axioms of associative algebras with
$O(s^3)$ lines, total size $O(s^4\log(2s))$ and line depth
$2d+\lceil\log_2 s\rceil+O(1)$. The construction of these identity
proofs and the bounds on their size and depth are formalized in
Lean~4. The translations between identity proofs and Frege proofs are
proved on paper.
\end{abstract}

\section{Introduction}\label{sec:intro}

\subsection{Background and the question}
A Frege proof is a sequence of propositional formulas in which every
line is an axiom or follows from earlier lines by one of finitely many
sound rules. All such systems are polynomially
equivalent~\cite{CookReckhow,Reckhow}. Whether every tautology has a
Frege proof of polynomial size is a central open problem of proof
complexity, and no superpolynomial lower bound is
known~\cite{KrajProof}.

Grochow and Pitassi~\cite{GP} introduced the ideal proof system (IPS).
An IPS refutation of a CNF is a single algebraic object, a certificate
that the constant $1$ lies in the ideal generated by polynomials
expressing the clauses. Li, Tzameret, and Wang~\cite{LTW} studied the
version in which the certificate is a noncommutative formula and the
commutators of the variables are added to the axioms. Whether a
noncommutative formula computes zero can be decided in deterministic
polynomial time~\cite{RS}, so such certificates can be checked
efficiently. Exponential lower bounds for noncommutative formulas have
been known since the work of Nisan~\cite{Nisan}. This is one reason
to relate them to Frege.

The main results of~\cite{LTW} place this system close to Frege. A
Frege refutation of size $s$ yields a noncommutative formula
certificate of size polynomial in $s$. Conversely, over $\Ft$ a
certificate of size $s$ yields a Frege refutation of size
$s^{O(\log s)}$. The quasipolynomial loss has a single source. To
prove in Frege that a noncommutative formula computes zero, the
argument of~\cite{LTW} first writes the formula as a sum of
homogeneous formulas and then follows the identity test of~\cite{RS}
on each component. The construction of Raz~\cite{Raz} used there
costs a quasipolynomial factor when the degree is unbounded, and
homogeneous formulas cannot avoid a superpolynomial cost in general.
The part of degree $d$ of $(1+x_1)\cdots(1+x_n)$ is the ordered
elementary symmetric polynomial. For $d=\lfloor\sqrt n\rfloor$ and
large $n$, every homogeneous noncommutative formula for it has size
$n^{\Omega(\log\log n)}$ over any field~\cite[Theorem~3.5]{FLST}. The
authors close with the following remark~\cite[p.~1459]{LTW}.
\begin{quote}
Although we left it open whether the simulation of noncommutative IPS
by Frege can be improved from quasi-polynomial down to polynomial
size, there is nothing to suggest at the moment this cannot be
achieved.
\end{quote}
We show that it can be achieved, over every fixed finite field and
with no restriction on the degree. The proof does not homogenize.

\subsection{Results}
Let $\Phi$ be a CNF and write $|\Phi|$ for its length, the number of
literal occurrences plus the number of clauses. Write $\ax_\Phi$ for the list of its clause
polynomials, the Boolean axioms $x_i(1-x_i)$, and the commutators
$x_ix_j-x_jx_i$ for $i<j$. A refutation in the noncommutative
formula ideal proof system (IPS) is a binary arithmetic formula $C(\x,\y)$ satisfying
\begin{equation}\label{eq:two}
 \eval C(\x,0)=0,\qquad \eval C(\x,\ax_\Phi)=1
 \quad\text{in the free algebra on }\x .
\end{equation}
A hat denotes the computed polynomial. The placeholders $\y$
index $\ax_\Phi$ and may occur with arbitrary multiplicity.

\begin{theorem}[polynomial equivalence]\label{thm:main}
Fix a finite field $\Fq$ and a Frege system.
Let $\Phi$ be an unsatisfiable CNF.
\begin{enumerate}
\item[(i)] A Frege refutation of $\Phi$ of size $s$ yields a
noncommutative formula IPS refutation of size $(s+1)^{O(1)}$ over $\Fq$.
\item[(ii)] Given $\Phi$ and a noncommutative formula IPS refutation
$C$ over $\Fq$, one can construct a Frege refutation from the clauses of
$\Phi$ of size at most
\[
 K_q N^{O(\log q)},\qquad N=2+|\Phi|+|C|.
\]
\end{enumerate}
Both translations run in deterministic polynomial time in the combined
length of the input CNF and the given proof, for fixed $q$.
\end{theorem}

Part (i) is due to Li, Tzameret, and Wang over the rationals and over
prime fields~\cite[Theorems 1.4 and 3.1]{LTW}. \Cref{prop:forward}
proves it over an arbitrary field. The argument follows theirs, with
one additional term in the product step (\cref{rem:product}).

Part (ii) is new and answers the question quoted above. Over $\Ft$,
Theorem~1.7 of~\cite{LTW} gives a Frege proof of size $s^{O(\log s)}$,
and of polynomial size when the refutation has degree $O(\log n)$.
The authors consider it highly plausible that their simulation
extends to any fixed finite field~\cite[p.~1431]{LTW}.
\Cref{tab:compare} summarizes the comparison. The constant $K_q$
depends on the representation of the field and on the Frege system.
\Cref{rem:exponent} discusses the exponent.

\begin{table}[htbp]
\centering
\caption{Simulations between Frege and noncommutative formula IPS on
a CNF $\Phi$. Here $s$ is the size of the given refutation and
$N=2+|\Phi|+s$.}\label{tab:compare}
\smallskip
\begin{tabular}{@{}llll@{}}
\toprule
Direction & Source & Field & Size of the result\\
\midrule
Frege to IPS & \cite[Theorem 3.1]{LTW} & $\mathbb Q$ or a prime field & $s^{O(1)}$\\
 & \cref{prop:forward} & any field & $(s+1)^{O(1)}$\\[2pt]
IPS to Frege & \cite[Theorem 1.7]{LTW} & $\Ft$ & $s^{O(\log s)}$\\
 & \cref{thm:main}(ii) & any fixed $\Fq$ & $K_qN^{O(\log q)}$\\
\bottomrule
\end{tabular}
\end{table}

The core of part (ii) is a statement about polynomial identities that
does not mention propositional logic. It concerns the equational
calculus $\EF$ of associative unital $\K$-algebras
(\cref{sec:calculus}), whose lines are equations between formulas.

\begin{theorem}[short proofs of noncommutative identities]\label{thm:identity}
Let $F$ be a noncommutative formula of size $s$ and depth $d$ over
any field $\K$. Given field arithmetic and a zero test, a deterministic
algorithm decides whether $\eval F=0$ in $\free X$. On acceptance
it constructs a single $\EF$ derivation of $F=0$ that meets all
four bounds simultaneously.
\[
\begin{array}{ll@{\qquad}ll}
 \text{number of lines} & O(s^3) &
 \text{total tree size} & O(s^4\log(2s))\\
 \text{maximum line size} & O(s^2) &
 \text{maximum depth} & 2d+\lceil\log_2 s\rceil+O(1)
\end{array}
\]
Decision and proof construction together use $O(s^4)$ field
operations and zero tests.
\end{theorem}

That $\eval F=0$ can be decided in deterministic polynomial time goes
back to~\cite{RS}. \Cref{thm:identity} adds a derivation of the
identity whose size is polynomial and whose depth exceeds $2d$ by a
logarithmic term only. The depth bound is what makes the translation
to Frege polynomial.

\begin{corollary}[field independence]\label{cor:field}
A size-$s$ noncommutative formula IPS refutation of $\Phi$ over a
fixed finite field $\Fq$ gives a refutation over every field, of size
$(2+|\Phi|+s)^{O(1)}$ with an exponent depending only on $q$.
\end{corollary}
\begin{proof}
Apply \cref{thm:main}(ii) over $\Fq$ and then \cref{prop:forward} over
the second field.
\end{proof}
By \cref{thm:main}, superpolynomial lower bounds in the input
length transfer in either direction on the same CNF family.

\begin{remark}[the earlier identity bound]\label[remark]{rem:ltw}
Theorem~1.8 of Li, Tzameret, and Wang~\cite[p.~1433]{LTW} states a
polynomial bound for the Boolean translation of arbitrary noncommutative
formula identities over $\Ft$. The argument on pp.~1445--1446 applies
Lemma~4.9 to syntactically homogeneous components of quasipolynomial
size. It therefore gives a quasipolynomial bound in the original formula
size, as in Theorem~1.7 and the overview on p.~1444. Their preprint
separates the two bounds in Theorems~4.7 and~4.11~\cite{LTWpre}.
Section~4.7 of the journal article leaves the polynomial simulation open.
We give an independent proof of the polynomial bound, in the form of
\cref{thm:identity,cor:binary}, and a constructive simulation in
\cref{sec:simulation}.
\end{remark}

\subsection{Technical overview}
The two conditions in \eqref{eq:two} are polynomial identities. The
clauses force every axiom to vanish on Boolean inputs, so inside Frege
the two evaluations of $C$ must agree, although one is $0$ and the
other is $1$. The difficulty is to prove the two identities in Frege.
We apply \cref{thm:identity} to $F_0=C(\x,0)$ and
$F_1=C(\x,\ax_\Phi)-1$ after balancing, and then translate each line
of the two derivations (\cref{fig:overview}).

\emph{Continuations.}
Let $F$ be a noncommutative formula, and let $z_i$ be the letter at
its $i$th variable occurrence from the left. A nonempty word has a
unique first letter. Once the occurrence at position $i$ supplies
that letter, the remaining letters come from leaves farther to the
right, and they are produced by a short formula $G_i$, the product of
the factors that remain to be read. Put $G_0=F$. Expanding by the
first letter gives
\[
             G_j=d_{j0}+\sum_{i>j} d_{ji}z_i G_i
\]
with scalars $d_{ji}$. These equations describe a weighted automaton
whose states are the occurrences, in the manner of the position
construction~\cite{AM}. For $i>0$ the formula $G_i$ is, up to
bracketing and unit factors, the c-continuation of the $i$th
occurrence in the sense of Champarnaud and Ziadi~\cite{CZ}, in the
weighted form of~\cite{COZ}.

\emph{The pivot order.}
For each letter $x$, the coefficients $d_{ji}$ with $z_i=x$ form a
strictly upper triangular transition matrix $M_x$. Close the span of
the row selecting $G_0$ under all $M_x$. If $F$ is zero, each row $b$
in this space gives a vanishing combination $\sum_jb_jG_j$. Take the
reduced echelon basis of the space. Multiplying a basis row by $M_x$
uses only rows with later pivots. The first-letter expansion of the
combination that belongs to one basis row therefore involves only the
combinations that belong to later rows. Proving their equations in
reverse order ends at $F=0$ (\cref{sec:position,sec:equations}). At no
point is a word separated from words of other degrees.

\emph{Writing the lines.}
The bounds of \cref{thm:identity} depend on how these equations are
written. Every line is a balanced sum over the same list of positions,
so adding two rows needs only local rearrangements, and each later
pivot is used for one letter only. This gives $O(s^3)$ lines of size
$O(s^2)$ whose depth exceeds that of the continuations by
$\lceil\log_2s\rceil+O(1)$.

\emph{From identities to Frege.}
We represent the value of a subformula in $\Fq$ by $q$ Boolean
formulas, one for each field element. An arithmetic gate multiplies
the size of this representation by about $2q$, so a line of depth
$\Delta$ costs $O_q((2q)^{\Delta})$ symbols. We therefore balance the
certificate first, without reordering its factors. The lines of the
two identity proofs then have depth $O(\log N)$, and the total size is
$N^{O(\log q)}$ (\cref{sec:simulation}).

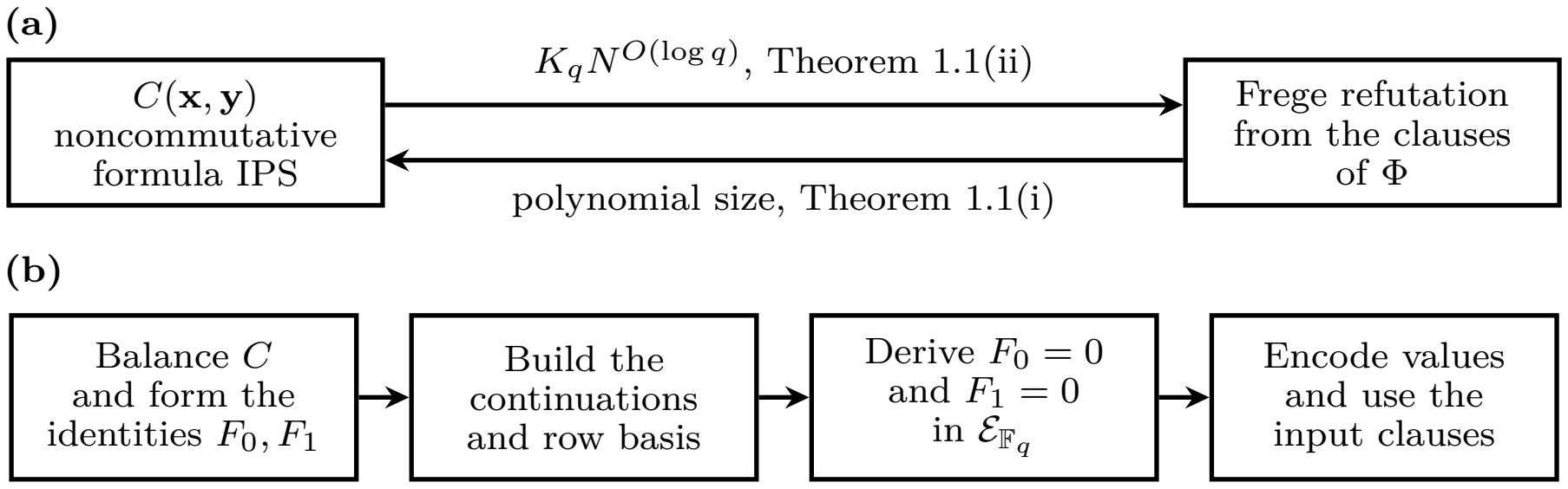
\begin{figure}[htbp]
\centering
\begin{tikzpicture}[x=1cm,y=1cm,line width=1pt,font=\footnotesize,
 box/.style={draw,align=center,inner xsep=3.5pt,inner ysep=4pt,line width=1pt},
 a/.style={-{Stealth[length=5.2pt,width=4.8pt]},line width=1pt}]
\node[anchor=west] at (0,0.82) {\textbf{(a)}};
\node[box,minimum width=2.85cm,minimum height=1.11cm] (ips) at (1.6,0)
 {$C(\mathbf x,\mathbf y)$\\[-1pt]noncommutative\\[-1pt]formula IPS};
\node[box,minimum width=2.85cm,minimum height=1.11cm] (fr) at (10.57,0)
 {Frege refutation\\[-1pt]from the clauses\\[-1pt]of $\Phi$};
\draw[a] ([yshift=6pt]ips.east) -- node[above=1pt] {$K_q N^{O(\log q)}$, \cref{thm:main}(ii)} ([yshift=6pt]fr.west);
\draw[a] ([yshift=-6pt]fr.west) -- node[below=1pt] {polynomial size, \cref{thm:main}(i)} ([yshift=-6pt]ips.east);
\node[anchor=west] at (0,-1.07) {\textbf{(b)}};
\begin{scope}[every node/.style={box,minimum height=1.25cm,minimum width=2.63cm}]
\node (s) at (1.51,-2.02) {Balance $C$\\[-1pt]and form the\\[-1pt]identities $F_0,F_1$};
\node (t) at (4.56,-2.02) {Build the\\[-1pt]continuations\\[-1pt]and row basis};
\node (u) at (7.61,-2.02) {Derive $F_0=0$\\[-1pt]and $F_1=0$\\[-1pt]in $\mathcal E_{\mathbb F_q}$};
\node (v) at (10.66,-2.02) {Encode values\\[-1pt]and use the\\[-1pt]input clauses};
\end{scope}
\draw[a] (s)--(t);\draw[a] (t)--(u);\draw[a] (u)--(v);
\end{tikzpicture}
\caption{The two simulations for fixed $q$. \textup{(a)} The upper arrow
uses $N=2+|\Phi|+|C|$. The lower arrow is the forward simulation
of Li, Tzameret, and Wang~\cite{LTW}, proved here over every field
(\cref{sec:forward}). \textup{(b)} The construction of the upper
arrow. The two equational proofs use no clause hypotheses.}
\label{fig:overview}
\end{figure}

\subsection{Related work}
Grochow and Pitassi~\cite{GP} connected simulation of IPS
to short proofs of polynomial identity testing
axioms. Forbes, Shpilka, Tzameret, and Wigderson~\cite{FSTW} relate
IPS to its linear form and prove lower bounds for subsystems of IPS.
Grochow~\cite{Grochow} shows that IPS is p-simulated by a
Cook--Reckhow proof system if and only if PIT is in NP. Pitassi and
Tzameret~\cite{PT} survey the connection between algebraic proof
complexity and polynomial identity testing, including the
noncommutative IPS characterization of Frege. The proof
of~\cite{LTW} uses the algorithm of Raz and Shpilka~\cite{RS}
and the homogenization construction of Raz~\cite{Raz}.
We use the position construction, c-continuations and the forward
space of weighted automata~\cite{AM,COZ,CZ,Kiefer,Schutz,Tzeng}. The
automaton and its zero test are classical. What we add is the order
of proof given by the reduced echelon basis, and the equational
derivation with its bounds. Related methods occur in
noncommutative identity testing~\cite{AMS} and in the prefix bases
of Uezato and Sonoda~\cite[Theorem 11.5]{US} for threshold Frege.
In recent work, Chatterjee, Chatterjee, Ghosal, and
Mukhopadhyay~\cite{CCGM} extend the quasipolynomial simulation
of~\cite{LTW} over $\Ft$ to their system $\mathrm{PC}_{k,2}$-IPS.
There are two blocks of noncommuting variables, variables of different
blocks commute, and $k-2$ further variables commute with all others.
The overhead is quasipolynomial for fixed
$k$~\cite[Theorem~1.2]{CCGM}. For noncommutative formulas
\cref{thm:main} makes it polynomial.

Equational proofs of polynomial identities, with equations between
formulas as lines, were introduced by Hrube\v{s} and
Tzameret~\cite{HT09}; see also~\cite{HT}. Li and
Tzameret~\cite[Section~2.4.2]{LiT} note that removing the
commutativity axiom for multiplication from the circuit version of
this system gives a proof system for noncommutative identities. The
calculus of \cref{sec:calculus} is of this kind, for formulas.
Tzameret~\cite{Tza} studies polynomial calculus over noncommutative
formulas with commutator axioms and shows that it polynomially
simulates Frege~\cite[Theorem~3.3]{Tza}.

\subsection{Organization}
\Cref{sec:prelim} fixes the proof systems and the size measures.
\Cref{sec:position} defines the continuations and the pivot order.
\Cref{sec:equations} writes the identity proof and proves
\cref{thm:identity}. \Cref{sec:simulation} proves
\cref{thm:main}(ii), and \cref{sec:forward} proves part~(i).
\Cref{sec:formal} describes the Lean formalization, and
\cref{sec:discussion} lists open problems.
\Cref{app:constants} derives the explicit constants of the verified
proof generator. \Cref{app:normal} restates \cref{thm:main} as a
characterization of Frege proof size by two-sided representations
of $1$.

\section{Proof systems and sizes}\label{sec:prelim}

\subsection{Formulas}
The words in a finite alphabet $X$ form a basis of the free
associative algebra $\free X$ over a field $\K$. Write $\eps$ for
the empty word and $[w]f$ for the coefficient of $w$ in $f$.
An arithmetic formula is an ordered binary tree with leaves in
$X\cup\K$ and gates $+$ and $\cdot$. We write $A-B$ for
$A+(-1)\cdot B$. Size counts all nodes and depth counts edges
on the longest root-to-leaf path. A zero formula computes the
zero polynomial, so all its word coefficients vanish. We write
$\lg n=\lceil\log_2\max(1,n)\rceil$.

Each scalar is one symbol. Addition, subtraction, multiplication,
inversion of a nonzero scalar and a zero test each cost one field
request. Running times are stated as numbers of field requests.
The time spent writing formula trees and comparing leaf labels is
counted separately and is polynomial in the sizes of the input and
the output.
Equality of labels is decidable. For a fixed finite field we fix an
encoding of the scalars, and input lengths include the binary indices
of the variables.

\subsection{Frege}
Fix a finite sound and implicationally complete Frege system on
$\neg,\wedge,\vee,\top,\bot$. We abbreviate $\neg A\vee B$ by
$A\to B$ and use both implications for $A\leftrightarrow B$.
A line is a hypothesis or an instance of a truth-preserving rule
applied to earlier lines, possibly with no premises. The size of a
proof counts every symbol of every line. There is no extension rule.
We use the polynomial equivalence of Frege
systems~\cite{CookReckhow,Reckhow,KrajProof}.

A refutation of $\Phi$ derives $\bot$ from its clauses, used as
hypotheses. Recall that $|\Phi|$ counts the literal occurrences and
the clauses of $\Phi$. A refutation need not use every clause, so its
size can be smaller than $|\Phi|$. Converting a refutation into a
proof of $\neg\Phi$ costs a polynomial in the size of the refutation
and in $|\Phi|$~\cite{KrajBA}. The variables of $\Phi$ are those
occurring in it.

\begin{lemma}[fixed templates]\label{lem:templates}
If $\tau_1,\ldots,\tau_k\models\tau_0$ for fixed formulas in
$p_1,\ldots,p_r$, the instance under $p_i\mapsto A_i$ has a
derivation from the instantiated premises of size
$O(1+\sum_i |A_i|)$.
\end{lemma}
\begin{proof}
Make the substitution in a fixed derivation. Each $p_i$ has a
constant number of occurrences.
\end{proof}

\subsection{Noncommutative formula IPS}
We use the following form of the encoding
in~\cite[Definitions 1.2 and 1.6]{LTW}.

\begin{definition}\label{def:ips}
For $\Phi=\kappa_1\wedge\cdots\wedge\kappa_r$ in $x_1,\ldots,x_n$,
put $t(x_i)=1-x_i$ and $t(\neg x_i)=x_i$. The list $\ax_\Phi$
contains
\begin{enumerate}
\item[(a)] $Q_k=t(\ell_1)\cdots t(\ell_w)$ for each clause
$\kappa_k=\ell_1\vee\cdots\vee\ell_w$, in its given order,
\item[(b)] $\delta(x_i)=x_i-x_i^2$ for $1\le i\le n$,
\item[(c)] $[x_i,x_j]=x_ix_j-x_jx_i$ for $1\le i<j\le n$.
\end{enumerate}
The empty product is $1$. There is a separate placeholder for each
entry. A refutation is a formula $C(\x,\y)$ satisfying \eqref{eq:two}.
Its size is $|C|$.
\end{definition}

On Boolean inputs with $1$ for true, $Q_k$ vanishes exactly when
$\kappa_k$ holds. The identities in \eqref{eq:two} are formal.
For example $xy-yx$ vanishes at every Boolean point but is nonzero
in the free algebra. The algorithm takes an actual formula tree.
For existence statements we may take a minimum realization
as in~\cite{LTW}.

\subsection{Equational derivations}\label{sec:calculus}
Lines of $\EF$ are equations between arithmetic formulas, as
in~\cite{HT09}, and multiplication is not assumed
commutative~\cite[Section~2.4.2]{LiT}.
For arbitrary formulas $A,B,C$ and scalars $\alpha,\beta$, the axiom
schemes are
\begin{align*}
 \mathrm{(E1)}\quad & A=A &
 \mathrm{(E2)}\quad & A+B=B+A,\\
 \mathrm{(E3)}\quad &(A+B)+C=A+(B+C) &
 \mathrm{(E4)}\quad & A+0=A,\\
 \mathrm{(E5)}\quad &(AB)C=A(BC) &
 \mathrm{(E6)}\quad & A\cdot1=1\cdot A=A,\\
 \mathrm{(E7)}\quad &A\cdot0=0\cdot A=0 &
 \mathrm{(E8)}\quad & \alpha A=A\alpha .
\end{align*}
We also use both distributive laws
\[
 \mathrm{(E9)}\qquad A(B+C)=AB+AC,\qquad
 (A+B)C=AC+BC
\]
and constant evaluation
\[
 \mathrm{(E10)}\qquad
 \alpha+\beta=\gamma,\qquad \alpha\beta=\eta,
 \quad \gamma=\alpha+\beta,\quad\eta=\alpha\beta\text{ in }\K .
\]
In (E6) each product is equated to $A$, and in (E7) each product
is equated to $0$. Scheme (E8) moves a scalar across a formula.
In (E10) the right side of each equation is a single scalar.
The rules are symmetry, transitivity, and binary congruence
\[
 \frac{A_1=B_1\qquad A_2=B_2}{A_1\circ A_2=B_1\circ B_2}
 \qquad(\circ\in\{+,\cdot\}).
\]
The size of a line $A=B$ is $|A|+|B|$. Its depth is the maximum of
the depths of the two sides. A derivation has the sum of the line sizes
and the maximum of the line depths. An inference may cite an earlier line by reference.
Every formula occurrence on the new line contributes its full tree
size. Every scheme holds in all associative unital $\K$-algebras. In particular $\EF\vdash A=B$ implies $\eval A=\eval B$.

We will use the interchange
$(A+B)+(C+D)=(A+C)+(B+D)$, obtained by reassociating, swapping
the middle terms and reassociating back. We also use
$B(\alpha A)=\alpha(BA)$ by (E5) and (E8), and
$\alpha A+\beta A=(\alpha+\beta)A$ by (E9) and (E10).
Each calculation takes a constant number of lines.

\section{From variable occurrences to pivots}\label{sec:position}

Fix a formula $F$ of size $s$ and depth $d$. Number its $m$
variable leaves from left to right. The letter $z_i$ at position
$i$ may occur at several positions. Put $p=m+1$ and write $X_F$
for the letters of $F$.

\subsection{What remains after a letter}
For a node $u$ write $F_u$ for its subtree and $P_u$ for the
product still to be read after that subtree. Set $P_\rho=1$ at
the root. At a gate $u$ with left and right children $v,w$, put
\[
 \begin{array}{c|cc}
     & P_v & P_w\\ \hline
     F_v+F_w & P_u & P_u\\
     F_vF_w  & F_wP_u & P_u
 \end{array}
\]
Thus $P_u$ is the right-associated product of the right siblings
at the product gates where the path from $u$ enters from the
left, in order from $u$ to the root, with a final unit.
These subtrees are disjoint. Together with the connecting gates
they give size at most $2s$ and depth at most $2d$.

Let $G_0=F$ and $G_i=P_{u_i}$ for the leaf $u_i$ at position $i>0$.
Call these formulas the \emph{continuations}. For $i>0$ they
agree, up to bracketing and unit factors, with the c-continuations
of~\cite{COZ,CZ} for expressions without star;
compare~\cite[Proposition~4.1]{COZ}. Put
$A_0=1$ and $A_i=z_iG_i$ for $i>0$.
We use row vectors throughout, with $e_i$ the $i$th unit row.

\begin{proposition}[first-letter equations]\label{cor:first}
One traversal constructs a scalar matrix $D=(d_{ji})_{0\le j,i\le m}$
such that in the free algebra
\begin{equation}\label{eq:first}
      G_j=\sum_{i=0}^m d_{ji} A_i
         =d_{j0}+\sum_{i>j}d_{ji}z_iG_i,\qquad
      d_{ji}=0\quad(1\le i\le j).
\end{equation}
The traversal uses $O(sp)$ field operations.
\end{proposition}
\begin{proof}
Visit $u$ with a row $r$ representing $P_u=\sum_i r_i A_i$.
Return a row representing $F_uP_u$. Start at $\rho$ with $e_0$.
\begin{itemize}
\item A scalar $\alpha$ returns $\alpha r$. A variable at position
$i$ records $r$ as row $D_i$ of $D$ and returns $e_i$.
\item At a sum visit both children with $r$ and add their rows.
\item At a product visit the right child first. Its returned row
represents $F_wP_u=P_v$. Pass it to the left child and return the
left child's row, since $F_v(F_wP_u)=(F_vF_w)P_u$.
\end{itemize}
The row returned at the root is $D_0$ because $F_\rho P_\rho=F\cdot1$.
A visit introduces only positions in its own subtree in addition
to the entering support. Thus the positive positions in the row
passed to a child lie strictly to the right of that child's
subtree. This proves triangularity at every recorded leaf.
Each node uses at most one row addition or scaling.
\end{proof}

The coefficients in \eqref{eq:first} are the transition weights and
final weights of the c-continuation automaton
of~$F$~\cite[Definition~4.3]{COZ}, which is isomorphic to the position
automaton~\cite[Theorem~4.2]{COZ}.

\begin{example}\label[example]{ex:first}
Over $\Ft$ take
\[
 F=\bigl(((1+x)(1+y)+1)+y\bigr)+x(1+y).
\]
This formula has $17$ nodes, depth $5$, and five variable occurrences.
The continuations are displayed in \cref{fig:tree}. Omitting zero terms, \eqref{eq:first} gives
\begin{align*}
 G_0&=xG_1+yG_2+yG_3+xG_4,\\
 G_1&=1+yG_2,\qquad G_4=1+yG_5,\qquad G_2=G_3=G_5=1 .
\end{align*}
Position 5 does not contribute to the first equation. Its left factor
$x$ has zero constant term.
\end{example}

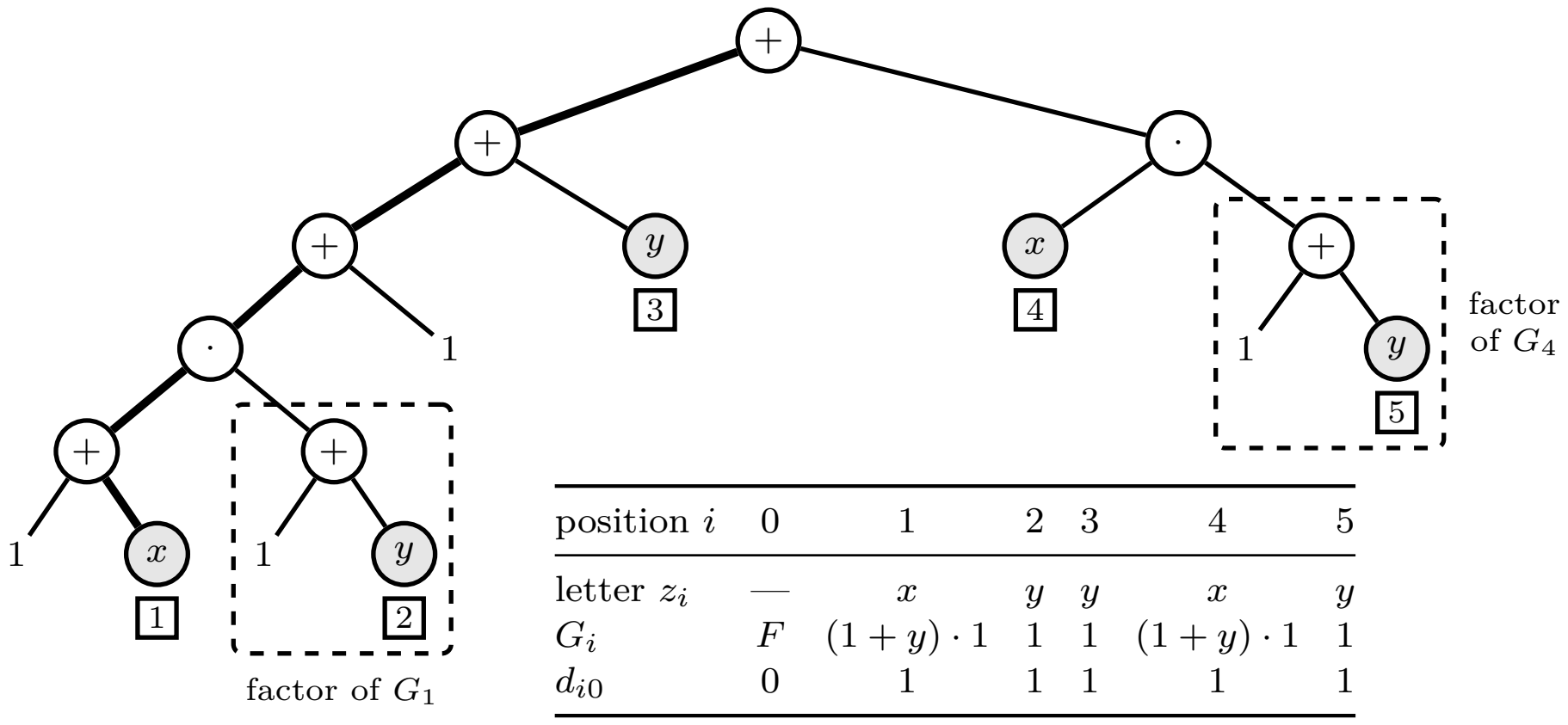
\begin{figure}[htbp]
\centering
\begin{tikzpicture}[x=1cm,y=1cm,line width=1pt,font=\footnotesize,
 g/.style={circle,draw,line width=1pt,inner sep=0pt,minimum size=13.5pt},
 var/.style={g,fill=black!10},
 c/.style={inner sep=1pt},
 idx/.style={draw,inner sep=1.45pt,font=\scriptsize,minimum size=8.5pt},
 edge/.style={line width=1pt}]
\node[g] (a) at (5.91,0) {$+$};
\node[g] (b) at (3.75,-.79) {$+$};
\node[g] (c) at (2.50,-1.58) {$+$};
\node[g] (d) at (1.62,-2.37) {$\cdot$};
\node[g] (e) at (.67,-3.16) {$+$};
\node[g] (f) at (2.57,-3.16) {$+$};
\node[c] (e1) at (.13,-3.95) {$1$};
\node[var] (x1) at (1.21,-3.95) {$x$};
\node[c] (f1) at (2.03,-3.95) {$1$};
\node[var] (y2) at (3.11,-3.95) {$y$};
\node[c] (c1) at (3.46,-2.37) {$1$};
\node[var] (y3) at (5.04,-1.58) {$y$};
\node[g] (a2) at (9.06,-.79) {$\cdot$};
\node[var] (x4) at (7.96,-1.58) {$x$};
\node[g] (g) at (10.16,-1.58) {$+$};
\node[c] (g1) at (9.58,-2.37) {$1$};
\node[var] (y5) at (10.74,-2.37) {$y$};
\foreach \u/\v in {a/a2,b/y3,c/c1,d/f,e/e1,f/f1,f/y2,a2/x4,a2/g,g/g1,g/y5}
 \draw[edge] (\u)--(\v);
\foreach \u/\v in {a/b,b/c,c/d,d/e,e/x1} \draw[line width=1.8pt] (\u)--(\v);
\foreach \u/\k in {x1/1,y2/2,y3/3,x4/4,y5/5}
 \node[idx,below=2pt of \u] (id\k) {\k};
\node[draw,dashed,line width=1pt,rounded corners=2pt,fit=(f)(f1)(y2)(id2),inner sep=3pt] (b1) {};
\node[draw,dashed,line width=1pt,rounded corners=2pt,fit=(g)(g1)(y5)(id5),inner sep=3pt] (b2) {};
\node[below=1pt of b1,font=\scriptsize] {factor of $G_1$};
\node[right=1pt of b2,font=\scriptsize,align=center] {factor\\of $G_4$};
\node[anchor=west,inner sep=0pt] at (4.15,-4.31)
{\renewcommand{\arraystretch}{1.05}\setlength{\tabcolsep}{3.8pt}
\begin{tabular}{@{}lcccccc@{}}
\toprule
position $i$ & $0$ & $1$ & $2$ & $3$ & $4$ & $5$\\
\midrule
letter $z_i$ & --- & $x$ & $y$ & $y$ & $x$ & $y$\\
$G_i$ & $F$ & $(1+y)\cdot 1$ & $1$ & $1$ & $(1+y)\cdot 1$ & $1$\\
$d_{i0}$ & $0$ & $1$ & $1$ & $1$ & $1$ & $1$\\
\bottomrule
\end{tabular}};
\end{tikzpicture}
\caption{Continuations in \cref{ex:first}. The framed indices distinguish
the five variable occurrences. On the bold path from position 1 to the
root only one product gate is entered from the left. Its right subtree
is the dashed factor of $G_1$. The other dashed subtree supplies $G_4$.}
\label{fig:tree}
\end{figure}

\subsection{Which equations to prove first}
Put $c=(d_{00},\ldots,d_{m0})^\T$. For $x\in X_F$ retain in $D$
the positive columns $i$ with $z_i=x$ and set the others to zero.
The resulting matrix $M_x$ is strictly upper triangular.
Write $M_{x_1\cdots x_k}=M_{x_1}\cdots M_{x_k}$ and $M_\eps=I_p$.

\begin{lemma}[reachable rows]\label{lem:reach}
We have $[w]\eval{G_j}=e_j M_wc$. Hence $\eval F=0$ exactly when
every row of $V=\Span_\K\{e_0M_w:w\in X_F^*\}$ annihilates $c$.
\end{lemma}
\begin{proof}
The column of empty-word coefficients is $c$. By \eqref{eq:first},
prefixing $x$ multiplies the coefficient column on the left by
$M_x$. Induct on word length and take $j=0$.
\end{proof}

For each $b\in V$, the polynomial $\sum_j b_jG_j$ vanishes
when $F$ does. Indeed its coefficient at $w$ is $bM_wc$, and
$V$ is closed under every $M_x$. A basis therefore suffices to
express the zero relations we need.

\begin{lemma}[pivot order]\label{lem:basis}
Let $b_1,\ldots,b_h$ be the reduced row echelon basis of $V$ with
pivots $\pi_1<\cdots<\pi_h$. Then $h\le p$, $b_1=e_0$, and
\begin{equation}\label{eq:pivot}
 b_iM_x=\sum_{j>i}\gamma^x_{ij}b_j,\qquad
 \gamma^x_{ij}=(b_iM_x)_{\pi_j}.
\end{equation}
\end{lemma}
\begin{proof}
The row $e_0=e_0M_\eps$ lies in $V$. Column $0$ of every $M_x$ is
zero, so every other spanning row $e_0M_w$ vanishes there. Hence
$b_1=e_0$. The space $V$ is closed under each $M_x$, and the pivot
entries of a row of $V$ are its coefficients in the reduced basis.
This gives the formula for $\gamma^x_{ij}$. Since $M_x$ is strictly
upper triangular, $b_iM_x$ vanishes through column $\pi_i$, so
$\gamma^x_{ij}=0$ for $j\le i$.
\end{proof}

The basis can be computed without enumerating words. We scan the
columns from left to right and add at most one pivot per column.

\begin{lemma}[forward scan]\label{lem:scan}
The basis of \cref{lem:basis} and all coefficients $\gamma^x_{ij}$
can be computed with $O(p^4)=O(s^4)$ field operations and zero tests.
\end{lemma}
\begin{proof}
\emph{The scan.} Keep an array of rows $U_0,\ldots,U_m$. The row
$U_k$ is the basis row with pivot $k$, or zero while there is none.
Initially $U_0=e_0$ and the other rows are zero. The residual of a
row $v$ with respect to the current array is
\[
             R(v)=v-\sum_{j=0}^m v_j U_j .
\]
For $k=1,\ldots,m$ in turn, do the following.
\begin{enumerate}
\item[(1)] For $i=0,\ldots,k-1$ compute $y=R(U_iM_{z_k})$, and stop at
the first $i$ with $y_k\ne0$.
\item[(2)] If there is no such $i$, leave the array unchanged.
\item[(3)] Otherwise put $\bar y=y/y_k$ and update all rows
simultaneously,
\begin{equation}\label{eq:update}
              U_j\gets U_j+(\mathbf{1}_{j=k}-(U_j)_k)\,\bar y
                        \qquad(0\le j\le m).
\end{equation}
\end{enumerate}
The update sets $U_k=\bar y$ and clears column $k$ in the other rows.

\emph{Invariants.} Before column $k$ is processed, the rows $U_j$
with $j\ge k$ are zero and the following hold.
\begin{enumerate}
\item[(I1)] Every row $U_j$ lies in $V$.
\item[(I2)] A nonzero row $U_j$ vanishes before column $j$, has entry
$1$ at $j$, and has entry $0$ at every other index of a nonzero row.
\item[(I3)] Every $U_j$ with $j>0$ is supported on positions whose
letter is $z_j$, and $U_0=e_0$.
\item[(I4)] For all $i$ and $x$, the residual $R(U_iM_x)$ vanishes in
columns $0,\ldots,k-1$.
\end{enumerate}
All four hold at the start, since $e_0M_x$ vanishes in column $0$.

We first record two consequences. By (I2), a residual vanishes at
the index of every nonzero row. A row $U_iM_x$ is supported on
positions with letter $x$. By (I3) the rows subtracted in its residual
have the same support, so $R(U_iM_x)$ is supported on positions with
letter $x$ as well. In particular its entry at $k$ is zero unless
$x=z_k$. This is why step~(1) tests only the letter $z_k$.

\emph{The skip case.} If step~(1) finds no row, every residual
$R(U_iM_x)$ vanishes at column $k$. With (I4) this gives (I4) for
$k+1$. The array is unchanged.

\emph{The update case.} The row $y$ vanishes before column $k$ by
(I4), vanishes at the index of every nonzero row, and is supported on
positions with letter $z_k$. It lies in $V$ because $V$ is closed
under $M_{z_k}$ and contains the rows of the array. Hence $\bar y$
begins at $k$ with entry $1$, and (I1)--(I3) hold after the update.
For (I3) note that $(U_j)_k\ne0$ forces $j>0$ and $z_j=z_k$.

Write $R'$ for the residual with respect to the updated array. For
every row $v$,
\[
            R'(v)=R(v)-R(v)_k\,\bar y .
\]
Thus $R'(v)$ vanishes at column $k$, and it vanishes in an earlier
column whenever $R(v)$ does. It remains to see that $R(vM_x)$ vanishes
before column $k$ for each updated row $v$. An updated row is a
combination of an old row and $\bar y$. For old rows this is (I4).
The row $\bar yM_x$ vanishes through column $k$ because $M_x$ is
strictly upper triangular, and the rows subtracted in its residual have
indices larger than $k$, so they vanish through column $k$ as well.
By linearity (I4) holds for $k+1$.

\emph{Termination.} After the last column, (I4) says that the span of
the array is closed under every $M_x$. It contains $e_0$ and lies in
$V$ by (I1), so it equals $V$. By (I2) the nonzero rows form the
reduced row echelon basis. The coefficients are read off from
\eqref{eq:pivot}.

\emph{Cost.} There are at most $p^2$ pairs $(k,i)$ in step~(1). Each
requires a product of a row with a matrix and one reduction, that is,
$O(p^2)$ operations. The at most $p$ updates and the final products
$b_iM_x$ fit the same $O(p^4)$ bound, and $p\le s+1$.
\end{proof}

\begin{figure}[htbp]
\centering
\begin{tikzpicture}[x=1cm,y=1cm,line width=1pt,font=\footnotesize,
 st/.style={draw,circle,inner sep=0pt,minimum size=14.2pt},
 fin/.style={st,double,double distance=1pt},
 a/.style={-{Stealth[length=5.2pt,width=4.8pt]},line width=1pt,shorten >=.7pt},
 box/.style={draw,align=center,inner sep=3.4pt,minimum width=1.99cm}]
\node[anchor=west] at (0,1.83) {\textbf{(a)}};
\node[st] (z) at (.58,0) {$0$};
\node[fin] (a) at (2.19,1.40) {$1$};
\node[fin] (b) at (4.06,1.40) {$2$};
\node[fin] (c) at (4.06,0) {$3$};
\node[fin] (d) at (2.19,-1.40) {$4$};
\node[fin] (e) at (4.06,-1.40) {$5$};
\draw[a] (-.05,0)--(z);
\draw[a] (z)--node[above left,inner sep=1.3pt] {$x$}(a);
\draw[a] (z)--node[above,inner sep=1.3pt,pos=.65] {$y$}(b);
\draw[a] (z)--node[below,inner sep=1.3pt] {$y$}(c);
\draw[a] (z)--node[below left,inner sep=1.3pt] {$x$}(d);
\draw[a] (a)--node[above,inner sep=1.5pt] {$y$}(b);
\draw[a] (d)--node[above,inner sep=1.5pt] {$y$}(e);
\node[anchor=west] at (4.86,1.83) {\textbf{(b)}};
\node[box] (f) at (5.92,0) {$b_1=e_0$\\ $H_1=G_0$};
\node[box] (g) at (8.44,1.19) {$b_2=e_1+e_4$\\ $H_2=G_1+G_4$};
\node[box] (h) at (11.14,0) {$b_3=e_2+e_5$\\ $H_3=G_2+G_5$};
\node[box] (i) at (8.44,-1.19) {$b_4=e_3+e_5$\\ $H_4=G_3+G_5$};
\draw[a] (f)--node[above left,inner sep=1pt] {$x$}(g);
\draw[a] (g)--node[above right,inner sep=1pt] {$y$}(h);
\draw[a] (f)--node[above,inner sep=1.5pt] {$y$}(h);
\draw[a] (f)--node[below left,inner sep=1pt] {$y$}(i);
\end{tikzpicture}
\caption{From positions to proof order in \cref{ex:rows}.
\textup{(a)} An edge $j\to i$ labeled $z_i$ has $d_{ji}=1$.
Double circles mark $d_{j0}=1$. \textup{(b)} An edge $i\to j$
labeled $z$ has $\gamma^z_{ij}=1$. The two $y$-edges from $b_1$
give a sum. The equations $H_i=0$ are derived in reverse index order.}
\label{fig:rows}
\end{figure}
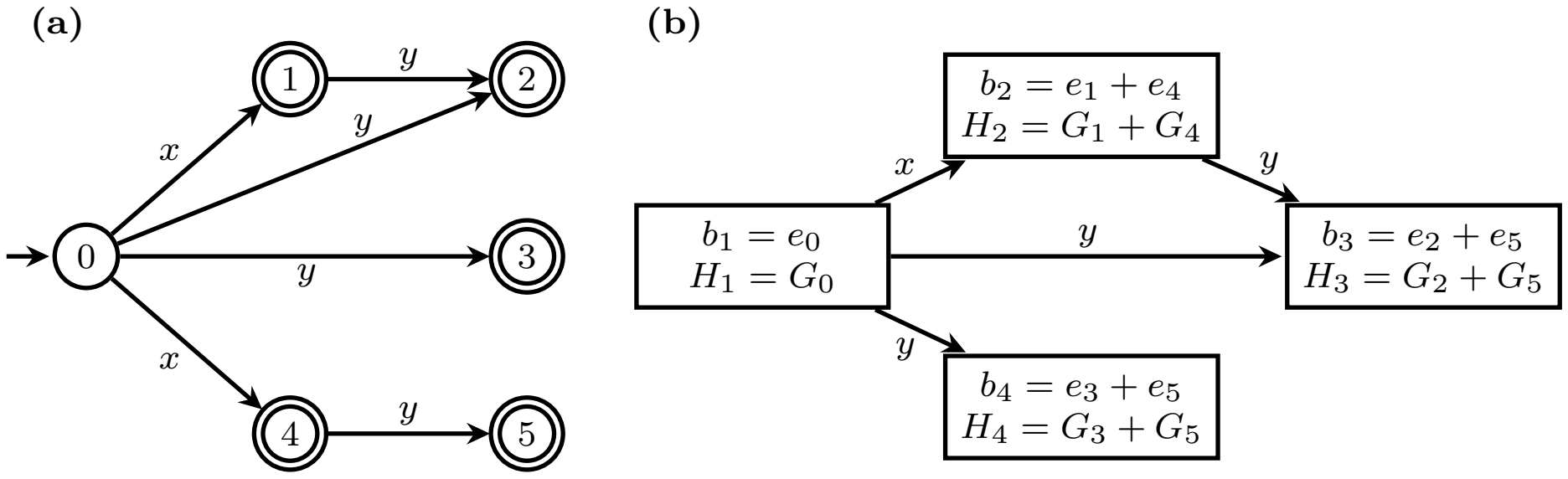

\begin{example}[continued]\label[example]{ex:rows}
In \cref{ex:first} the distinct nonzero rows $e_0M_w$ are $e_0$, $e_1+e_4$, $e_2+e_3$, and $e_2+e_5$.
The reduced basis is
\[
 b_1=e_0,\qquad b_2=e_1+e_4,\qquad
 b_3=e_2+e_5,\qquad b_4=e_3+e_5 .
\]
Each row annihilates $c=(0,1,1,1,1,1)^\T$.
The only nonzero products are $b_1M_x=b_2$,
$b_1M_y=b_3+b_4$, and $b_2M_y=b_3$. The final pivot illustrates the update.
Scanning column~3 replaces
the former row $e_2+e_3$ at pivot~2 by $e_2+e_5$, while the new
row combines two word lengths,
\[
           b_4=e_0M_y+e_0M_xM_y .
\]
For $H_i=\sum_j(b_i)_jG_j$, the arrows of \cref{fig:rows}
give the equations below after dropping zero terms and unit factors.
\[
 H_3=H_4=1+1=0,\qquad H_2=yH_3,\qquad
 H_1=xH_2+y(H_3+H_4).
\]
In the last equation the two copies of $yG_5$ cancel. Reading
from the terminal rows back to $H_1=F$ proves the identity.
\end{example}

\section{Writing the identity proof}\label{sec:equations}

Each time a continuation appears on a proof line, we pay for its
entire tree. Two choices keep this cost small. Every sum uses the same positions,
so adding two rows needs only local rearrangements. Each later
pivot belongs to just one letter, so the equations used for
different first letters have disjoint sets of pivot indices.

\subsection{Linear combinations}
A balanced sum splits
a list of $n\ge2$ terms after the first $\lceil n/2\rceil$ terms
and recurses. Its depth above the terms is $\lg n$. The empty sum is zero. We may enlarge $p$ from $m+1$ to any value up to $2s$ by
appending zero entries to $A,G$ and zero rows and columns to $D$.
Extend the basis rows and transition matrices by zeros as well. These extra
positions have no letter. For a list $B$ of $p$ atoms write
\[
                  T_B(v)=\sum_{j=0}^{p-1}v_jB_j
\]
with this bracketing, retaining every term even if $v_j=0$.

\begin{lemma}[one row]\label{lem:canonical}
Let $B$ be a list of $p$ atoms of size $O(s)$ and depth at most
$2d+1$. We can derive
\begin{align*}
 T_B(u)+T_B(v)&=T_B(u+v),& \alpha T_B(v)&=T_B(\alpha v),\\
 T_B(0)&=0,& T_B(e_j)&=B_j .
\end{align*}
For a letter $x$ we can also derive
\begin{equation}\label{eq:distribute}
   x\,T_B(v)=\sum_{j=0}^{p-1}x(v_jB_j) .
\end{equation}
Finally, from $p$ equations $E_j=E'_j$ between formulas of size
$O(s)$ and depth at most $2d+3$ we can derive
\begin{equation}\label{eq:assemble}
   \sum_{j=0}^{p-1}E_j=\sum_{j=0}^{p-1}E'_j .
\end{equation}
All sums are balanced. Each derivation uses $O(p)$ lines and
$O(ps\log(2p))$ tree nodes in all. Every line has size $O(ps)$ and
depth at most $2d+\lg p+O(1)$.
\end{lemma}
\begin{proof}
At each split, pair the halves of two sums by the interchange
in \cref{sec:calculus}, or distribute a scalar over the two halves.
At a leaf collect or multiply the coefficients and evaluate them.
For the last two equations reduce the zero products, using the unit
law at the designated position. Lift the two child equations by
congruence and finish by transitivity.

Each node with $k$ leaves below it requires a constant number of
new lines of size $O(ks)$. The sublists at each level are disjoint,
so one level costs $O(ps)$ symbols. There are $O(p)$ nodes and
$1+\lg p$ levels. Each intermediate line adds only a constant
depth to a balanced subtree, since child equations are proved
before they are used.

For \eqref{eq:distribute} apply the left distributive law (E9) at
each split and lift the two child equations by congruence. For
\eqref{eq:assemble} lift the given equations by congruence along the
tree of the balanced sum. The same count applies to both.
\end{proof}

\begin{lemma}[combining rows]\label{lem:combining}
Given $r\le p$ equations $W_j=T_B(v_j)$ with $W_j$ satisfying the
atom bounds, we can derive
\[
        \sum_{j=1}^r\alpha_jW_j=T_B\Big(\sum_{j=1}^r\alpha_jv_j\Big).
\]
Given $T_B(v_j)=0$ instead, we can derive
$T_B(\sum_j\alpha_jv_j)=0$. Both constructions take $O((r+1)p)$ lines and
$O((r+1)ps\log(2p))$ tree nodes, with the same maximum line size
and depth as in \cref{lem:canonical}.
\end{lemma}
\begin{proof}
At a leaf scale both sides. At a join add the two child equations
and immediately combine their indexed sums by \cref{lem:canonical}.
In the first calculation the other side contains at most $r$
scaled atoms in a balanced sum. In the second it reduces to zero.
At no stage do we write a sum of $r$ full rows. For $r=0$ use
$T_B(0)=0$.
\end{proof}

\subsection{From the traversal to the last line}
The traversal of \cref{cor:first} can be read as a derivation. Each
row it computes becomes an equation between a formula and an indexed
sum.

\begin{lemma}[traversal]\label{lem:traversal}
There is a single derivation of the equations
\begin{equation}\label{eq:rows}
                    G_j=T_A(D_j)\qquad(0\le j<p)
\end{equation}
with $O(sp)$ lines and total size $O(s^2p\log(2p))$. Every line has
size $O(ps)$ and depth at most $2d+\lg p+O(1)$.
\end{lemma}
\begin{proof}
Follow the traversal of \cref{cor:first}. When a node $u$ is entered
with a row $r$, the equation $P_u=T_A(r)$ has already been derived.
When the visit returns a row $r'$, it has derived $F_uP_u=T_A(r')$.
The traversal starts at the root with $1=T_A(e_0)$, which is the last
equation of \cref{lem:canonical} because $A_0=1$.
\begin{itemize}
\item At a scalar $\alpha$ multiply the entering equation by $\alpha$
and apply the scaling equation of \cref{lem:canonical}. This gives
$\alpha P_u=T_A(\alpha r)$.
\item At the variable leaf $u_i$ the entering equation is
$G_i=T_A(D_i)$, which is \eqref{eq:rows} for $j=i$. Return
$z_iG_i=T_A(e_i)$, which holds because $z_iG_i$ is the formula $A_i$.
\item At a sum both children are entered with the entering equation
of $u$. They return $F_vP_u=T_A(r_v)$ and $F_wP_u=T_A(r_w)$.
Distribute $P_u$ on the right by (E9) and add the two rows by
\cref{lem:canonical}.
\item At a product enter the right child with the entering equation
of $u$. It returns $F_wP_u=T_A(r_w)$, and $F_wP_u$ is the formula
$P_v$. This is therefore the entering equation of the left child,
which returns $F_v(F_wP_u)=T_A(r_v)$. Reassociate by (E5).
\end{itemize}
The root returns $F\cdot1=T_A(D_0)$. Removing the unit by (E6) gives
\eqref{eq:rows} for $j=0$. For a padded position the equation is
$0=T_A(0)$.

Every formula $F_uP_u$ has size $O(s)$ and depth at most $2d+1$.
Each of the $s$ visits uses a constant number of applications of
\cref{lem:canonical} and a constant number of further lines of size
$O(ps)$.
\end{proof}

Let $H_i=T_G(b_i)$, now with all coefficients and positions written
out, for the echelon basis in \cref{lem:basis}.
To derive $H_i=0$, suppose we already have $H_j=0$ for $j>i$.
For a letter $x$ define $J_x=\{j>i:z_{\pi_j}=x\}$. The column
at $\pi_j$ of $M_x$ vanishes unless its letter is $x$.
Thus \eqref{eq:pivot} gives
\begin{equation}\label{eq:pivotgroups}
        b_iM_x=\sum_{j\in J_x}\gamma^x_{ij}b_j,\qquad
        \sum_{x\in X_F}|J_x|=h-i .
\end{equation}
Every later pivot is charged to only one letter.

\begin{lemma}[row step]\label{lem:rowstep}
If $\eval F=0$, we can derive $H_i=0$ from \eqref{eq:rows}
and the later zero equations with $O(p^2)$ new lines and total
size $O(p^2s\log(2p))$. The maximum line size is $O(ps)$ and
the depth is at most $2d+\lg p+O(1)$.
\end{lemma}
\begin{proof}
Write $b=b_i$. Apply the two parts of \cref{lem:combining}
to \eqref{eq:rows} with coefficients $(b)_j$, and
to the later zero equations with coefficients from
\eqref{eq:pivotgroups}, respectively. This gives
\begin{equation}\label{eq:bD}
             H_i=T_A(bD),\qquad T_G(bM_x)=0\quad(x\in X_F).
\end{equation}
For $v=bM_x$ we derive $xT_G(v)=T_A(v)$. By \eqref{eq:distribute},
$xT_G(v)=\sum_jx(v_jG_j)$. In a column $j$ labeled $x$ we have
$A_j=xG_j$, and $x(v_jG_j)=v_j(xG_j)=v_jA_j$ by the calculation in
\cref{sec:calculus}. In every other column $v_j=0$, and both
$x(v_jG_j)$ and $v_jA_j$ reduce to zero by (E7). Now
\eqref{eq:assemble} gives $\sum_jx(v_jG_j)=T_A(v)$. Since
$T_G(v)=0$ by \eqref{eq:bD}, it follows that $T_A(bM_x)=0$.
Combine these equations over all letters. The sum of the rows
$bM_x$ agrees with $bD$ in positive columns and has zeroth entry
zero. Since $(bD)_0=bc=0$ by \cref{lem:reach}, the resulting
indexed sum is precisely $T_A(bD)$. This proves $H_i=0$.

The initial combination costs $O(p)$ applications of
\cref{lem:canonical}. The letter groups together require
$O(\sum_x(1+|J_x|))=O(p)$ by \eqref{eq:pivotgroups}. Distributing
the letters and adding the resulting equations cost another
$O(p)$ such applications.
\end{proof}

\begin{proof}[Proof of \cref{thm:identity}]
Compute $D$ by the traversal in \cref{cor:first}, then run the scan of
\cref{lem:scan}. By \cref{lem:reach}, the input is zero if and
only if $b_ic=0$ for every basis row. On acceptance construct
\eqref{eq:rows} by \cref{lem:traversal} and apply \cref{lem:rowstep} for
$i=h,h-1,\ldots,1$. Finally $H_1=T_G(e_0)=G_0=F$
by \cref{lem:canonical}. If there are no variables, the sum of
the successor rows is empty and the same argument applies.

The traversal and the row steps together use $O(sp+p^3)$ lines
of size $O(ps)$ each. Adding their costs level by level gives
\[
  O\bigl((s^2p+p^3s)\log(2p)\bigr)=O(s^4\log(2s)).
\]
Each line has
depth at most $2d+\lg p+O(1)$, where $\lg p\le\lg s+1$.
The scan uses $O(p^4)$ field operations and tests. The traversal
uses $O(sp)$ and each row step $O(p^2)$ more, since all the later
positions used in the letter groups are disjoint. The recursive
instructions construct each new line with earlier premises already
available. Writing out the trees and recording these references take
polynomial time.
\end{proof}

The algorithm, the legality of its output and the four bounds are
formalized in Lean~4 (\cref{sec:formal}). \Cref{app:constants}
derives the constants and gives the cost on \cref{ex:first}. The two
Frege translations are proved on paper in the next two sections.

\section{From a certificate to a Frege refutation}\label{sec:simulation}

Fix $\K=\Fq$. The field encoding below costs $O_q((2q)^{\Delta})$
symbols for a formula of depth $\Delta$. To keep $\Delta$
logarithmic, we balance the certificate before applying
\cref{thm:identity}.
Balancing takes place in the free algebra, outside the Frege proof.

\subsection{Balancing without reordering factors}
\begin{lemma}[balancing]\label{lem:balance}
A formula with $\ell$ leaves can be transformed in polynomial time
into a formula for the same free polynomial with at most $\ell^2$
leaves and depth at most $3\log_{3/2}\ell+1$.
\end{lemma}
\begin{proof}
Use ordered balancing~\cite{Brent,LTW}. Leave $\ell\le2$ unchanged.
Otherwise descend through a larger child until a subtree $B$ first
has at most $2\ell/3$ leaves. Then $\ell/3<\ell_B\le2\ell/3$.
Walking back up, keep the current polynomial in the form $aBb+c$,
initially omitting both units and the zero. At a sum add the sibling
$S$ to $c$. At a right product replace $b,c$ by $bS,cS$, and at a
left product replace $a,c$ by $Sa,Sc$. Keep an absent zero absent
in products.

Each sibling occurs at most once among $a,b$ and at most once
in $c$. Counting omitted parts as empty, we have
$\ell_a+\ell_b,\ell_c\le\ell-\ell_B$. Balance the four parts
recursively. By induction the new leaf count is at most
\[
  \ell_a^2+\ell_B^2+\ell_b^2+\ell_c^2
  \le 2(\ell-\ell_B)^2+\ell_B^2\le\ell^2 ,
\]
where the last inequality follows by convexity on $[1/3,2/3]$
for $\ell_B/\ell$. Each level adds at most three gates to a path
and makes at most four calls of relative size at most $2/3$.
This gives the depth and time bounds.
\end{proof}

\subsection{Encoding field values}

For $a\in\K$ define the Boolean formula $\enc{G}{a}$ asserting that
$G$ has value $a$. We evaluate the variables on Boolean inputs, with
$0,1$ embedded in $\K$. For a variable use
$\enc{x}{1}=x$, $\enc{x}{0}=\neg x$ and $\enc{x}{a}=\bot$
otherwise. For a scalar $\alpha$ use $\top$ when $\alpha=a$ and
$\bot$ otherwise. At either binary operation $\circ$ set
\begin{equation}\label{eq:encode}
 \enc{G\circ H}{a}=
 \bigvee_{\substack{b,b'\in\K\\ b\circ b'=a}}
       \big(\enc{G}{b}\wedge\enc{H}{b'}\big).
\end{equation}
Fix the pair order and bracketing. Write
$\|G\|=\sum_{a\in\K}|\enc{G}{a}|$. Across all outputs, each child
coordinate occurs $q$ times, once per choice of the other input.
Thus
\[
 \|G\circ H\|\le q(\|G\|+\|H\|)+2q^2,\qquad
 \|G\|\le 6q(2q)^{\depth(G)} ,
\]
where the second bound follows by summing the recurrence from the
leaf bound $q+1$. Validity and equality are expressed by
\begin{align*}
 \val(G)&=\Big(\bigvee_{a\in\K}\enc{G}{a}\Big)
    \wedge\bigwedge_{a\ne b}\neg\big(\enc{G}{a}\wedge\enc{G}{b}\big),\\
 \Eqv{G}{H}&=\bigwedge_{a\in\K}
                \big(\enc{G}{a}\leftrightarrow\enc{H}{a}\big).
\end{align*}

\begin{lemma}\label{lem:valid}
Frege can derive $\val(E)$ for all subformulas $E$ of $G$ in a
single derivation of size $O_q(\|G\|)$.
\end{lemma}
\begin{proof}
Leaves give fixed tautologies. At a gate, if each of the two child
tuples has a unique true coordinate, the operation table selects
exactly one output. Apply \cref{lem:templates} to this implication
in $2q$ variables at cost $O_q(\|E\|)$.
Since $\|E\|\ge q(\|U\|+\|V\|)$ for children $U,V$, summing over
successive levels costs at most $K_q\|G\|\sum_{j\ge0}q^{-j}$.
\end{proof}

\begin{proposition}[translation]\label{prop:translate}
Given an $\EF$ derivation of $\lambda$ lines of depth at most
$\Delta$, one can construct a single Frege derivation of size at most
$K_q\lambda(2q)^{\Delta}$ containing $\Eqv{F}{G}$ for every line
$F=G$ and $\val(E)$ for every subformula $E$ of a line.
\end{proposition}
\begin{proof}
Establish validity for all subformulas of the two sides by
\cref{lem:valid}. For an axiom give each schematic formula a
tuple of $q$ variables. If the tuples are valid, the two sides
select the same value. This gives finitely many templates,
including the choices of scalars in (E8) and (E10).
Symmetry and transitivity use coordinatewise equivalence.
For congruence, equivalence of both pairs of child tuples implies
equivalence of their outputs in \eqref{eq:encode}. All these
templates have fixed size for $q$ fixed. Every tuple substituted
in them, including the middle tuple in transitivity, comes from
a formula of depth at most $\Delta$. The validity and template
proofs therefore cost $O_q((2q)^{\Delta})$ per line.
\end{proof}

\subsection{Using the clauses}\label{sec:clauses}

Let $C$ be a refutation of $\Phi$ as in \cref{def:ips}. Write $s=|C|$
and $N=2+|\Phi|+s$, and assume that $\Phi$ has no empty clause. Let
$C^\circ$ be the balanced formula for $C$ from \cref{lem:balance}.
Substitution of polynomials for the placeholders is an algebra
homomorphism, so $C^\circ$ satisfies both identities in \eqref{eq:two}.

Choose a formula $\widetilde A$ for each axiom $A$ in $\ax_\Phi$. For a
clause of width $w$ let $\widetilde Q$ be the balanced product of the
literal factors $t(\ell_1),\ldots,t(\ell_w)$ of \cref{def:ips}, in
their given order and bracketed like a balanced sum. For a Boolean axiom use $x_i(1-x_i)$ and for a
commutator use $x_ix_j-x_jx_i$. Set
\[
 F_0=C^\circ(\x,0),\qquad
 \widetilde C=C^\circ(\x,\widetilde{\ax}_\Phi),\qquad
 F_1=\widetilde C+(-1).
\]
The proof of \cref{thm:main}(ii) has four steps, stated as
\cref{lem:two,lem:vanish,lem:agree,lem:contra}.

\begin{lemma}[the two zero formulas]\label{lem:two}
The formulas $F_0$ and $F_1$ compute the zero polynomial. Both have
size at most $S=O(s^2(1+|\Phi|))$ and depth at most
$3\log_{3/2}s+\lg|\Phi|+4$.
\end{lemma}
\begin{proof}
The first claim is \eqref{eq:two} for $C^\circ$. The formula $C$ has
at most $s$ leaves. By \cref{lem:balance}, $C^\circ$ has at most $s^2$
leaves, fewer than $2s^2$ nodes, and depth at most $3\log_{3/2}s+1$.
A literal factor has depth at most $2$, so $\widetilde Q$ has size
$O(w)$ and depth at most $\lg w+2$, where $w\le|\Phi|$. The other
axiom formulas have constant size and depth at most $3$. Since
$|\Phi|\ge2$, every axiom formula has size $O(1+|\Phi|)$ and depth at
most $\lg|\Phi|+2$. Substitution takes place at the leaves of
$C^\circ$, and $F_1$ has one more gate above $\widetilde C$.
\end{proof}

\begin{lemma}[vanishing of the axioms]\label{lem:vanish}
For a Boolean axiom or a commutator, Frege proves
$\Eqv{\widetilde A}{0}$ in size $O_q(1)$. For a clause $\kappa$ of
width $w\ge1$, Frege derives $\Eqv{\widetilde Q}{0}$ from the
hypothesis $\kappa$ in size $O_q(w(2q)^{\lg w})=O_q(w^{2+\log_2q})$.
\end{lemma}
\begin{proof}
For a Boolean axiom or a commutator, $\Eqv{\widetilde A}{0}$ is a
tautology in at most two variables, of size bounded in terms of $q$.

Let $\kappa=\ell_1\vee\cdots\vee\ell_w$ and put $f_j=t(\ell_j)$.
Derive $\val(E)$ for all subformulas $E$ of $\widetilde Q$ by
\cref{lem:valid}. Each implication $\ell_j\to\enc{f_j}{0}$ is a fixed
tautology in one variable. At a product $E=E_1E_2$, a zero coordinate
of one factor and validity of the other imply $\enc{E}{0}$ by
\eqref{eq:encode}. In implication form this is the template
\[
 \bigl((\ell\to\enc{E_1}{0})\wedge\val(E_2)\bigr)
 \to(\ell\to\enc{E}{0})
\]
and its mirror image. Apply it along the path from $f_j$ to the root
of $\widetilde Q$, carrying $\ell_j$ as antecedent. This yields
$\ell_j\to\enc{\widetilde Q}{0}$ for every $j$. Combine these
implications by cases along the tree of the clause. With $\kappa$ as
hypothesis this gives $\enc{\widetilde Q}{0}$. Since $\enc{0}{0}$ is
$\top$ and $\enc{0}{a}$ is $\bot$ for $a\ne0$, validity of
$\widetilde Q$ then gives every coordinate of $\Eqv{\widetilde Q}{0}$.

By \cref{lem:templates}, an instance of the product template at $E$
has size $O_q(\|E\|)$. The subformula at distance $k$ from the root
of $\widetilde Q$ has depth at most $\lg w+2-k$, so the instances on
one path have total size $O_q(\sum_{k\ge0}(2q)^{\lg w-k})=O_q((2q)^{\lg w})$.
There are $w$ paths. The case distinction has $w-1$ steps of size
$O_q(w+(2q)^{\lg w})$, and validity costs $O_q(\|\widetilde Q\|)$.
Since $w\le(2q)^{\lg w}\le 2q\,w^{1+\log_2q}$, the total is as claimed.
\end{proof}

\begin{lemma}[agreement]\label{lem:agree}
Suppose that $\Eqv{\widetilde A}{0}$ has been derived for every axiom
formula $\widetilde A$ substituted in $\widetilde C$. Then Frege
derives $\Eqv{\widetilde C}{F_0}$ in additional size
$O_q(s^2(2q)^{\Delta})$, where $\Delta$ is the depth of $\widetilde C$.
\end{lemma}
\begin{proof}
For a node $u$ of $C^\circ$ let $\widetilde C_u$ and $F_{0,u}$ be the
results of the two substitutions in the subtree at $u$. Derive
$\Eqv{\widetilde C_u}{F_{0,u}}$ from the leaves to the root. At a
variable or a scalar the two formulas coincide, and every coordinate
is an instance of $p\leftrightarrow p$. At a placeholder the equation
is $\Eqv{\widetilde A}{0}$. At a gate use the congruence template from
the proof of \cref{prop:translate}. Each of the fewer than $2s^2$
nodes costs $O_q(\|\widetilde C_u\|+\|F_{0,u}\|)=O_q((2q)^{\Delta})$.
\end{proof}

\begin{lemma}[contradiction]\label{lem:contra}
From $\Eqv{F_0}{0}$, $\Eqv{F_1}{0}$, $\Eqv{\widetilde C}{F_0}$ and
$\val(F_0)$, Frege derives $\bot$ in size $O_q((2q)^{\Delta})$, where
$\Delta$ is the depth of $F_1$.
\end{lemma}
\begin{proof}
The equation $\Eqv{F_1}{0}$ yields $\enc{F_1}{0}$, because
$\enc{0}{0}$ is $\top$. Since $F_1=\widetilde C+(-1)$, by
\eqref{eq:encode} this coordinate is a disjunction over the pairs
$(b,b')$ with $b+b'=0$, and the conjunct $\enc{-1}{b'}$ is $\bot$
unless $b'=-1$. Hence $\enc{\widetilde C}{1}$ holds, and agreement
gives $\enc{F_0}{1}$. In the same way $\Eqv{F_0}{0}$ yields
$\enc{F_0}{0}$. Since $0\ne1$ in $\Fq$, this contradicts
$\val(F_0)$. Each step is an instance of a template in $O(q)$
variables, applied to coordinates of $F_0$, $\widetilde C$ and $F_1$.
\end{proof}

\begin{proof}[Proof of \cref{thm:main}(ii)]
An empty clause is $\bot$, and there is nothing to prove. Otherwise
construct $C^\circ$, $F_0$, $\widetilde C$ and $F_1$ as above.

\emph{The two identities.}
By \cref{lem:two}, $F_0$ and $F_1$ are zero formulas of size at most
$S$ and depth $O(\log N)$. Apply \cref{thm:identity} to both. The
resulting equational derivations have $O(S^3)=N^{O(1)}$ lines of depth
at most $\Delta_1=O(\log N)$. By \cref{prop:translate}, Frege derives
$\Eqv{F_0}{0}$ and $\Eqv{F_1}{0}$, together with validity for all
subformulas of $F_0$ and $F_1$, in size at most
$K_qS^3(2q)^{\Delta_1}=K_qN^{O(\log q)}$. No clause has been used yet.

\emph{The axioms.}
Apply \cref{lem:vanish} to every axiom whose placeholder occurs in
$C$. There are at most $s$ of them. The clauses among them are
distinct clauses of $\Phi$, so their widths sum to at most $|\Phi|$.
The total size is $O_q(s+|\Phi|^{2+\log_2q})$.

\emph{Agreement and contradiction.}
\Cref{lem:agree} gives $\Eqv{\widetilde C}{F_0}$ in size
$O_q(s^2(2q)^{\Delta_1})$, and \cref{lem:contra} gives $\bot$ in size
$O_q((2q)^{\Delta_1})$.

Adding the four contributions gives the bound $K_qN^{O(\log q)}$. All
templates are fixed once the field and the Frege system are fixed,
and each instance is written in time linear in its size. This gives a
polynomial-time construction.
\end{proof}

\begin{corollary}[Boolean identities over $\Ft$]\label{cor:binary}
Fix a Frege system whose language contains $\oplus$, $\wedge$ and the
constants. For a zero formula $F$ over $\Ft$, let $F_{\bool}$ be the
Boolean formula obtained by reading every sum as $\oplus$ and every
product as $\wedge$. Then $\neg F_{\bool}$ has a proof of size
$O(|F|^4\log(2|F|))$ in this system.
\end{corollary}
\begin{proof}
Read an equation $A=B$ as $\neg(A_{\bool}\oplus B_{\bool})$. The
finitely many axiom schemes and rules of $\Eqs_{\Ft}$ become sound
schemes in the language of the system. Each has a fixed derivation,
as in \cref{lem:templates}, whose proof applies to every Frege system.
Every line of the derivation in \cref{thm:identity} is therefore
translated at a cost linear in its own size. The last line
gives $\neg(F_{\bool}\oplus\bot)$, hence $\neg F_{\bool}$.
\end{proof}

The language matters here. If $\oplus$ is not available and each
$\oplus$ is written out in terms of $\neg,\wedge,\vee$, every argument
is duplicated, and deeply nested sums grow exponentially. For the
system of \cref{sec:prelim} the corresponding statement concerns the
balanced formula $F^\circ$ of \cref{lem:balance}.
\Cref{thm:identity,prop:translate} with $q=2$ give a Frege proof of
$\enc{F^\circ}{0}$ of size polynomial in $|F|$.

\begin{remark}[the exponent in \cref{thm:main}(ii)]\label[remark]{rem:exponent}
Write $s=|C|$. By \cref{lem:two} the two zero formulas have size
$S=O(s^2(1+|\Phi|))$ and depth at most
$3\log_{3/2}s+\lg|\Phi|+4<5.13\log_2 s+\log_2|\Phi|+5$. By
\cref{thm:identity} the two equational derivations have $O(S^3)$
lines of depth at most
$12.3\log_2 s+3\log_2(1+|\Phi|)+O(1)$. \Cref{prop:translate} then
gives a refutation of size
\[
 K_q\,s^{\,6+12.3\log_2(2q)}\,(1+|\Phi|)^{\,3+3\log_2(2q)} .
\]
We have not tried to optimize the exponent.
\end{remark}

\section{From Frege to certificates}\label{sec:forward}

We prove the forward simulation~\cite[Theorems 1.4 and 3.1]{LTW}
over any field. Using each derived premise once will keep the
certificate a small tree.

\subsection{From shared lines to a tree}
\begin{lemma}\label{lem:treelike}
A size-$s$ Frege refutation from clauses can be converted in
polynomial time into a tree-like refutation of size $O((s+1)^3)$
from the same clauses in a fixed complete Hilbert system with
modus ponens as its only nonaxiom rule.
\end{lemma}
\begin{proof}
For each fixed tautology used below unfold a fixed Hilbert proof
to a tree. Substitution costs linear size in the substituted
formulas. Write $\Lambda_i$ for the left-associated conjunction of
the first $i$ proof lines $L_1,\ldots,L_i$. Start with the hypothesis
or axiom instance $L_1$. At step $i$ put $\Lambda=\Lambda_{i-1}$.
Build a separate proof of $\Lambda\to(\Lambda\wedge L_i)$.

For a hypothesis use $L_i$ and
$L_i\to(\Lambda\to(\Lambda\wedge L_i))$. For a rule with premises
$L_{j_1},\ldots,L_{j_k}$, derive each $\Lambda\to L_{j_a}$ from
$\Lambda\to\Lambda$ by projecting down the conjunction. Each
projection uses the preceding line once, by a template such as
$(\Lambda\to(U\wedge V))\to(\Lambda\to U)$. Rule soundness gives a
fixed tautology with the $k$ projected implications as successive
antecedents and $\Lambda\to(\Lambda\wedge L_i)$ as consequent. Apply
modus ponens $k$ times, allowing $k=0$.

One final modus ponens uses the old tree for $\Lambda$ exactly once.
After the last step project $\bot$ from the last conjunction.

For the size, note that there are at most $s$ lines and that every
$\Lambda_i$ has size $O(s)$. A projection chain has at most $s$
steps. Each step is an instance of a fixed template on formulas of
size $O(s)$, so a chain has size $O(s^2)$. The rules of the system
have bounded arity, so each step $i$ uses a bounded number of chains
and adds $O(s^2)$ to the tree. The total is $O((s+1)^3)$.
\end{proof}

\subsection{Defects in the free algebra}

Use the translation from~\cite[Definition 1.3]{LTW},
\begin{align*}
 \tr(x_i)&=x_i,\quad \tr(\bot)=1,\quad \tr(\top)=0,\quad
 \tr(\neg A)=1-\tr(A),\\
 \tr(A\vee B)&=\tr(A)\tr(B),\\
 \tr(A\wedge B)&=1-(1-\tr(A))(1-\tr(B)).
\end{align*}
Each child appears once. On a Boolean assignment $a$,
$\tr(A)(1-a)=1-A(a)$ by induction. In particular tautologies
translate to polynomials vanishing on the Boolean cube.

A two-sided representation is a sum $\sum_\nu U_\nu R_\nu V_\nu$
with each $R_\nu$ a Boolean axiom or a commutator in the original
variables. We charge every occurrence.

The first statement of the next lemma corresponds
to~\cite[Lemma~3.4]{Tza}, which derives $fg-gf$ from the commutators
of the variables by a proof of size polynomial in $|f|+|g|$.

\begin{lemma}\label{lem:defects}
For arithmetic formulas $E_1,E_2$, the commutator $[E_1,E_2]$ has a
two-sided representation of size polynomial in $|E_1|+|E_2|$ using
only commutators. If $E=\tr(A)$, then $\delta(E)=E-E^2$ has a
two-sided representation of size polynomial in $|E|$.
Both are constructible in polynomial time.
\end{lemma}

\begin{proof}
Use bilinearity and the ordered identities
\begin{equation}\label{eq:comm}
 [UV,W]=U[V,W]+[U,W]V,\qquad
 [U,VW]=[U,V]W+V[U,W].
\end{equation}
Scalar and diagonal commutators vanish, and
$[x_j,x_i]=-[x_i,x_j]$. Each pair of leaf occurrences contributes
at most one term with at most one sibling factor per level.

For the Boolean defects use $\delta(1-U)=\delta(U)$ and
\begin{equation}\label{eq:defect}
 \delta(UV)=\delta(U)V^2+U\delta(V)+U[U,V]V .
\end{equation}
The first two terms sum to $UV-U^2V^2$, the last to $U^2V^2-UVUV$.
Recurse through the products and complements in $\tr$ until
reaching letters or $0,1$. Each child defect occurs once. For
a tree of size $t$, expand the $O(t)$ new commutators by
\eqref{eq:comm}. There are $O(t^2)$ terms per commutator, each
with at most $O(t)$ factors of size $O(t)$. This gives a
constructible representation of size $O((t+1)^5)$.
\end{proof}

\begin{remark}\label[remark]{rem:product}
With the opposite defect sign, the expression
in~\cite[p.~1439, (3.1)]{LTW} gives $U^2V^2-UV$.
To obtain $(UV)^2-UV$ one must also subtract $U[U,V]V$.
For example the matrices
\[
 U=\begin{pmatrix}1&0\\0&0\end{pmatrix},\qquad
 V=\begin{pmatrix}0&1\\0&1\end{pmatrix}
\]
are idempotent over every field, whereas $UV\ne0$ and $(UV)^2=0$.
Thus Boolean axioms alone do not suffice. The commutator in
\eqref{eq:defect} supplies the correction. The conclusion
of~\cite[Theorem 3.1]{LTW} is not affected. The commutator axioms are
available in the system, and \cref{lem:defects} supplies the missing
term at polynomial cost.
\end{remark}

\begin{lemma}\label{lem:axiom}
For each substitution instance $A$ of a fixed Hilbert axiom scheme,
$\tr(A)$ has a polynomial-size two-sided representation, constructible
in polynomial time.
\end{lemma}
\begin{proof}
Let $\sigma(p_1,\ldots,p_r)$ be one of the finitely many schemes.
Its translation $\tr(\sigma)$ is a fixed noncommutative polynomial in
the letters $p_1,\ldots,p_r$. Expand it into words. Sort each word by
adjacent swaps and contract repeated letters. Each change is a signed
two-sided multiple of a commutator $[p_a,p_b]$ or of a Boolean defect
$\delta(p_a)$. The remaining ordered multilinear polynomial vanishes
on the Boolean cube, because $\sigma$ is a tautology. Hence it is
zero formally, by setting its last variable to $0,1$ and inducting.
This gives a representation of $\tr(\sigma)$ in terms of the
relations $[p_a,p_b]$ and $\delta(p_a)$. It has constant size and is
computed once for each scheme.

Now let $A=\sigma(A_1,\ldots,A_r)$. Substitute $\tr(A_a)$ for $p_a$
throughout. The relations become $[\tr(A_a),\tr(A_b)]$ and
$\delta(\tr(A_a))$. Apply \cref{lem:defects} to each of them,
retaining the surrounding factors in order.
\end{proof}

\begin{proposition}\label{prop:forward}
For any field $\K$, a size-$s$ Frege refutation from the clauses of
$\Phi$ yields a noncommutative formula IPS refutation over $\K$ of
size $(s+1)^{O(1)}$.
\end{proposition}
\begin{proof}
Apply \cref{lem:treelike} and replace variables absent from $\Phi$
by $\bot$ throughout. Let $\ax'$ replace each $Q_k$ in $\ax_\Phi$
by $\tr(\kappa_k)$. At a proof node with conclusion $A$ construct
$C_A$ satisfying
\[
 \eval{C_A}(\x,0)=0,\qquad
 \eval{C_A}(\x,\ax')=\eval{\tr(A)} .
\]
At a hypothesis use its placeholder. At an axiom replace the middle
relation in each term of \cref{lem:axiom} by its placeholder.
For modus ponens, from $A$ and $A\to B$ put
\[
                 C_B=C_A\cdot\tr(B)+C_{A\to B}.
\]
The second invariant follows from $ab+(1-a)b=b$ with
$a=\eval{\tr(A)}$, $b=\eval{\tr(B)}$. The first is immediate.
Each premise is used once, so summing the polynomial costs
over the proof tree gives polynomial size. The root has
$\tr(\bot)=1$.

Finally apply the involutive automorphism $\theta(x_i)=1-x_i$
of the free algebra, fixing the placeholders. It sends
$\tr(\kappa_k)$ to the literal product $Q_k$ and fixes both
$\delta(x_i)$ and $[x_i,x_j]$. The result satisfies
\eqref{eq:two} with a constant factor increase in size. The
construction takes polynomial time in the proof and instance,
proving \cref{thm:main}(i).
\end{proof}

\section{Formalization}\label{sec:formal}

The construction of \cref{sec:position,sec:equations} is formalized in
Lean~4 (toolchain v4.36.0-rc2) with Mathlib. The development defines
noncommutative formulas over a field, the calculus $\EF$ with a
predicate for legal derivations, and the proof generator. Two theorems
are checked. The first states that the algorithm accepts a formula
exactly when all its word coefficients vanish, and that it makes at
most $200\,s^4$ field requests. The second states that on acceptance
the output is a legal derivation of $F=0$ without hypotheses that has
at most $30\,000\,s^3$ lines, total size at most
$1.5\cdot10^7\,s^4(1+\lg s)$, maximum line size at most
$1000\,s^2$ and depth at most $2d+\lg s+14$. Together
they give \cref{thm:identity} with explicit constants, for fields and
alphabets with decidable equality. \Cref{app:constants} derives the
constants from the construction and states what the two theorems
cover.

The exported proof terms were checked by the Lean kernel and by the
independent checker Nanoda. They depend only on the standard axioms
\texttt{propext}, \texttt{Quot.sound} and \texttt{Classical.choice}.
\Cref{lem:balance} and the two Frege translations of
\cref{sec:simulation,sec:forward} are not formalized.

The Lean sources, the exported proofs and the scripts that replay the
checks are in the following public repository.
\begin{center}
\url{https://github.com/chineseschrodingercat/frege-nc-ips-verification}
\end{center}

\section{Discussion and open problems}\label{sec:discussion}

By \cref{thm:main}, over a fixed finite field a superpolynomial lower
bound for Frege on a family of CNF formulas is equivalent to a
superpolynomial lower bound for noncommutative formula IPS on that
family. \Cref{cor:normal} states this equivalence without
placeholders, in terms of the representations of $1$ as a sum of
two-sided multiples of the axioms. We close with questions that the
proof leaves open.

\emph{The exponent.}
\Cref{rem:exponent} gives the exponent $6+12.3\log_2(2q)$ in $|C|$.
It has two sources. The balanced certificate has depth about
$5.13\log_2|C|$, which \cref{thm:identity} doubles, and the value
encoding multiplies the size by $2q$ at each level. We do not know
how far either factor can be reduced. A translation that avoids
balancing the certificate would be of particular interest.

\emph{Dependence on the field.}
For fixed $q$ the bound is polynomial, but its exponent grows with
$\log q$, and the constant $K_q$ depends on the sizes of the
templates.
\Cref{thm:identity} is uniform in the field. The dependence on $q$
enters only through the encoding of field values in
\cref{sec:simulation}. Is there a simulation whose size is polynomial
in $N$ and $\log q$ together?

\emph{Characteristic zero.}
\Cref{thm:identity} and \cref{prop:forward} hold over $\mathbb Q$.
The translation of \cref{sec:simulation} does not apply there, since
a formula over $\mathbb Q$ takes unboundedly many values on Boolean
inputs, and the bit lengths of the constants on the proof lines would
also have to be controlled. The authors of~\cite{LTW} remark that
the rationals could plausibly be handled as well, with further
technical complications. We do not know whether Frege polynomially
simulates noncommutative formula IPS over $\mathbb Q$.

\emph{Formalization.}
The Lean development covers \cref{thm:identity}. Formalizing
\cref{lem:balance} and the translations of
\cref{sec:simulation,sec:forward} requires a formal Frege system
together with the propositional templates used here. It would put
all of \cref{thm:main} on the same footing.

\emph{Partial commutation.}
The quasipolynomial simulation of~\cite{CCGM} applies to certificates
over two blocks of variables, where variables of different blocks
commute. Whether the pivot order of
\cref{sec:position} extends to that setting with polynomial overhead
is open. When two letters commute, either of them can come first,
and the order of the occurrences alone no longer gives a strict order
for the proof.

\appendix
\section{Explicit constants}\label{app:constants}

This appendix derives the constants in \cref{thm:identity} for the
program formalized in Lean (\cref{sec:formal}). The program runs the
forward scan of \cref{lem:scan} and writes the derivation of
\cref{sec:equations}. It accepts exactly the formulas whose word
coefficients all vanish. On acceptance it returns a list of equations
that is a legal derivation without hypotheses, contains the equation
of every pivot row and ends in $F=0$. The bounds in \cref{tab:cost}
hold simultaneously for this one list.

\begin{table}[htbp]
\centering
\caption{Bounds for one generated derivation and for its construction,
for an input of size $s\ge1$ and depth $d$. The size of a line counts
both sides of the equation. The last column gives the costs on
\cref{ex:first} over $\Ft$.}\label{tab:cost}
\smallskip
\begin{tabular}{@{}llr@{}}
\toprule
Quantity & Upper bound & \Cref{ex:first}\\
\midrule
Number of lines & $30\,000\,s^3$ & $994\,708$\\
Total size of the lines & $1.5\cdot10^7\,s^4(1+\lg s)$ & $50\,387\,756$\\
Size of one line & $1000\,s^2$ & $606$\\
Depth of either side & $2d+\lg s+14$ & $13$\\
Field operations and tests & $200\,s^4$ & $97\,849$\\
\bottomrule
\end{tabular}
\end{table}

\emph{The cost of one operation.}
Let $p=2^{\lg(s+1)}$, so that $s+1\le p\le2s$, and put $\sigma=s+4$
and $\eta=2d+1$. Every atom has size at most $\sigma$ and depth at
most $\eta$. Indeed, the sibling subtrees that make up a continuation
and the vertices of its path are disjoint in $F$, so that
$|G_i|\le s$, and the depth was bounded in \cref{sec:position}.
The derivation is assembled from operations on balanced sums over the
$p$ positions, such as the addition of two rows in
\cref{lem:canonical}. In the order of the first four rows of
\cref{tab:cost}, one operation costs at most
\[
   \bigl(100(2p-1),\ 10^4(\lg p+1)\,p\sigma,\ 100\,p\sigma,\
        \eta+\lg p+12\bigr).
\]
To see this, consider a subtree of the balanced sum with $k$
positions. The calculation at a leaf or at a join uses at most $100$
primitive lines, each of size at most $100k\sigma$. Summing the number
of lines over the $2p-1$ nodes of the tree, and the sizes over its
$\lg p+1$ levels, gives the first two entries. When derivations are
concatenated, the first two entries add and the last two do not grow.

\emph{The number of operations.}
The implementation allows $4s+3$ operations for the traversal of
\cref{lem:traversal}. It then performs a row step for each of the $p$
positions, with a zero row at each position that is not a pivot. In a
row step, at most $4p$ operations give the first equality in
\eqref{eq:bD}. The step then takes the letter of the first nonzero
entry, treats all later positions with that letter, removes this
group, and repeats. A group with $b$ eligible positions uses at most
$4b+1$ operations to combine rows. Restoring the letters, adding the
groups and including the final zero row bring the total for the
groups to at most $9p+1$. With the uses of transitivity, $15p$
operations suffice for one step. The traversal, the $p$ steps and the
source and closing equations therefore use at most
\[
              4s+3+17p^2\le75s^2
\]
operations. Substituting $p\le2s$, $p\sigma\le10s^2$ and
$\lg p\le\lg s+1$ in the cost of one operation gives the first four
rows of \cref{tab:cost}.

\emph{The arithmetic cost.}
The program may copy a field element and may request a sum, a
difference, a product, an inverse or a zero test. Only a test returns
a bit. In \eqref{eq:update} an inverse is requested only after a test
has shown that its argument is nonzero. Computing the matrix $D$
costs at most $sp$ requests. One candidate in step~(1) of the scan
costs at most $4p^2+p$ requests, for two products of a row with a
matrix and one subtraction. Each column tries at most $p$ candidates
with one test each, normalizes at most once at cost $1+p$, and
updates the rows at cost $p(1+2p)$. The final tests cost at most
$p(2p+1)$. The decision therefore uses at most
\[
        sp+4p^4+3p^3+5p^2+2p\le120s^4
\]
requests. On acceptance a further $sp$ requests suffice for the
traversal. Expanding one row uses at most $2p^2$ requests. A group
uses at most $p$ tests, $2pb$ arithmetic operations for the
combinations and $p$ subtractions. With the final search this is at
most $5p^2+p$ over all groups of a row, so $8p^2$ requests suffice
for each row. Thus $120s^4+sp+8p^3\le200s^4$ requests cover the whole
algorithm.

\emph{What the two Lean theorems state.}
In the namespace \texttt{FregeNcIPS.Handle}, the theorems \texttt{accepts}
and \texttt{charged} concern the same program, \texttt{write}. The
first identifies acceptance with the vanishing of all word
coefficients, bounds the number of field requests, and verifies that
every inverse is requested for a nonzero argument. The second proves
that the returned list is legal and satisfies the first four bounds
of \cref{tab:cost}. The list stores the conclusion first, so the
premises of a line lie farther down the list. Explicit references to
the premises can be recovered by checking the candidates, in
polynomial time. The bound on field requests does not include this
search, the time to print the trees, or the bit cost of the field
operations.

\emph{The example.}
Padding to a power of two is convenient for the induction on balanced
sums, but it is wasteful on small inputs. On \cref{ex:first} it gives
$32$ positions, of which only six belong to the original system. The
accompanying code contains a second implementation, a Python program
that uses six positions, retains only the actual pivots and reuses
repeated equations. On this example it produced $1680$ lines with
$126\,476$ tree nodes, and a rule checker verified that list line by
line. This program is not part of the Lean formalization.

\section{Two-sided representations}\label{app:normal}

\Cref{thm:main} can be restated without placeholders. Substituting the
axioms for the placeholder leaves of a refutation, one leaf at a time,
writes $1$ as a sum of two-sided multiples of the axioms. The
expansion follows the order of the leaves and preserves all
cancellations.

\begin{proposition}[two-sided form]\label{prop:normal}
Fix a field $\K$ and a CNF $\Phi$, and choose formulas of size at most
$\mu\ge1$ for the entries of $\ax_\Phi$. Let $C$ be a noncommutative
formula IPS refutation of $\Phi$ over $\K$ of size $s$ with $t$
placeholder leaves. Then there are entries $A_1,\ldots,A_t$ of
$\ax_\Phi$ and formulas $U_\nu,V_\nu$ in $\x$ alone such that
\begin{equation}\label{eq:normal}
  1=\sum_{\nu=1}^t \eval{U_\nu}\,A_\nu\,\eval{V_\nu}
      \quad\text{in }\free{\x},
\end{equation}
with $|U_\nu|\le 2s\mu$ and $|V_\nu|\le 2s$ for every $\nu$.
Conversely, entries $A_\nu$ and formulas $U_\nu,V_\nu$ that satisfy
\eqref{eq:normal}, with any number of terms, give a refutation of
size $O\bigl(\sum_\nu(|U_\nu|+|V_\nu|)\bigr)$.
\end{proposition}

\begin{proof}
Number the placeholder leaves of $C$ from left to right, counting
leaves that carry the same placeholder separately, and let $A_\nu$ be
the entry indexed by the placeholder at leaf $\nu$. Let $C_\nu$ be
obtained from $C$ by substituting the chosen formulas for the axioms
at the leaves $1,\ldots,\nu$ and $0$ at the leaves $\nu+1,\ldots,t$.
By \eqref{eq:two},
\[
 1=\eval{C_t}-\eval{C_0}
   =\sum_{\nu=1}^t (\eval{C_\nu}-\eval{C_{\nu-1}}).
\]
The trees $C_\nu$ and $C_{\nu-1}$ differ only at leaf $\nu$, where the
first has $A_\nu$ and the second has $0$. Follow the path from that
leaf to the root. At a sum gate the common sibling cancels in the
difference. At a product gate the difference is multiplied by the
common sibling, on the side on which the sibling stands. Hence
\[
  \eval{C_\nu}-\eval{C_{\nu-1}}=\eval{U_\nu}\,A_\nu\,\eval{V_\nu},
\]
where $U_\nu$ is the product of the left siblings at the product gates
of the path, from the outermost to the innermost, and $V_\nu$ is the
product of the right siblings, from the innermost to the outermost.
An empty product is $1$. A left sibling contains only leaves to the
left of leaf $\nu$, so its placeholders carry axioms in both trees.
A right sibling contains only leaves to the right, so its
placeholders are zero in both trees. The sibling subtrees are
disjoint in $C$. Counting one product gate for each sibling and at
most $\mu$ nodes for each substituted axiom gives the two size bounds.

For the converse let $y_A$ denote the placeholder of the entry $A$ and
take $\sum_\nu U_\nu\,y_{A_\nu}V_\nu$. It vanishes when the
placeholders are set to zero, and it computes $1$ under the
substitution of the axioms by \eqref{eq:normal}.
\end{proof}

Compare~\cite[Proposition~4.4]{FSTW}, which turns a commutative IPS
refutation into one that is linear in the placeholders. For formulas
that statement assumes $|\K|\ge d+1$, where $d$ bounds the degrees,
and its size bound depends on $d$, because the proof divides by a
placeholder variable. \Cref{prop:normal} has no condition on the field
or on the degree. It expands along the placeholder leaves and needs no
division.

\begin{corollary}[Frege size and two-sided representations]\label{cor:normal}
Fix a finite field $\Fq$ and a Frege system. For an unsatisfiable CNF
$\Phi$ let $f(\Phi)$ be the minimum size of a Frege refutation of
$\Phi$, and let $t_q(\Phi)$ be the minimum of
$\sum_\nu(|U_\nu|+|V_\nu|)$ over all identities \eqref{eq:normal} over
$\Fq$, with any number of terms. There are constants $a$ and $b$,
depending only on $q$ and the Frege system, such that
\begin{align*}
 t_q(\Phi)&\le (2+|\Phi|+f(\Phi))^a,\\
 f(\Phi)&\le (2+|\Phi|+t_q(\Phi))^b.
\end{align*}
\end{corollary}
\begin{proof}
For the first inequality, \cref{prop:forward} turns a Frege refutation
of size $f(\Phi)$ into a refutation $C$ of size
$s=(f(\Phi)+1)^{O(1)}$. The entries of $\ax_\Phi$ have formulas of
size $\mu=O(1+|\Phi|)$, and $C$ has at most $s$ placeholder leaves.
\Cref{prop:normal} then gives an identity with
$\sum_\nu(|U_\nu|+|V_\nu|)\le 2s^2(\mu+1)$. For the second inequality,
the converse in \cref{prop:normal} gives a refutation of size
$O(t_q(\Phi))$, to which \cref{thm:main}(ii) applies. Both bases are
at least $2$, so the constants are absorbed by the exponents.
\end{proof}

Let $(\Phi_n)$ be a family of unsatisfiable CNFs with
$|\Phi_n|\le n^{k}$ for a constant $k$, and let $I$ be an infinite
set of indices. By \cref{cor:normal}, $f(\Phi_n)$ is bounded by a
polynomial in $n$ for $n\in I$ if and only if $t_q(\Phi_n)$ is. Taking
$I$ to be the set of all indices shows that $f$ is polynomially
bounded on the family exactly when $t_q$ is. Letting $I$ range over
all infinite sets shows that $f(\Phi_n)=n^{\omega(1)}$ exactly when
$t_q(\Phi_n)=n^{\omega(1)}$.

One direction of this equivalence goes back to~\cite{LTW}. As observed
there after Corollary~1.5, their Theorem~1.4 reduces a
superpolynomial Frege lower bound to a superpolynomial lower bound on
the noncommutative formulas that are IPS refutations of the given
family, over $\mathbb Q$ or a prime field. \Cref{prop:forward} gives
the same reduction over every field, and \cref{thm:main}(ii) shows
that over a fixed finite field the two lower bound problems are
equivalent. A rank bound of
the kind introduced by Nisan~\cite{Nisan} can force a large formula
for a specified polynomial. A Frege lower bound obtained through
\cref{cor:normal} has to constrain every representation of $1$ of the
form \eqref{eq:normal}, including the cancellations among different
multiples of the axioms.

\phantomsection
\pdfbookmark[1]{Disclosure on AI Use}{ai-use}
\section*{Disclosure on AI Use}
The author directed the research. Under the author's direction,
OpenAI Codex developed the central proof strategy of using
continuations and a pivot order on the reachable row space to avoid
homogenization. Codex developed the initial mathematical arguments,
searched the literature, wrote and tested code, contributed to the
Lean formalization of Theorem~\ref{thm:identity}, prepared the TikZ
figures, and drafted the original manuscript.

Anthropic Claude checked the mathematical arguments, supplied missing
proof steps, sharpened several statements and bounds, and reorganized
the proofs into lemmas. Claude also drafted parts of the introduction
and the sections on formalization and discussion, and revised the
manuscript, figures, references, and code. OpenAI ChatGPT assisted
with an additional search for prior work and a citation audit.
Claude checked the findings against the cited sources.

The authors assume responsibility for all content.

\phantomsection
\pdfbookmark[1]{References}{references}
\end{document}